\documentclass{article}

\usepackage{titlesec}
\usepackage[utf8]{inputenc}
\usepackage[english]{babel}
\usepackage[nottoc]{tocbibind}
\usepackage{amsthm}
\usepackage{enumerate}
\usepackage{hyperref}
\usepackage{amssymb,amsmath,tikz}
\usepackage[T1]{fontenc}
\usepackage[utf8]{inputenc}
\usepackage{babel}
\usepackage[font=small,labelfont=bf,tableposition=top]{caption}
\usepackage{booktabs}
\usepackage{longtable}
\usepackage{pdflscape}
\usepackage{pgfplots}
\usepackage{subcaption}
\usepackage{tikz}
\usepackage{float}
\usepackage{algorithmic, geometry, algorithm}
\usepackage[numbers]{natbib}

\usepackage{amsmath,amsfonts,bm}

\def\eqref#1{equation~\ref{#1}}

\def\1{\bm{1}}

\def\vtheta{{\bm{\theta}}}

\def\vb{{\bm{b}}}
\def\vc{{\bm{c}}}
\def\vd{{\bm{d}}}

\def\vz{{\bm{z}}}

\DeclareMathAlphabet{\mathsfit}{\encodingdefault}{\sfdefault}{m}{sl}
\SetMathAlphabet{\mathsfit}{bold}{\encodingdefault}{\sfdefault}{bx}{n}

\usepackage{etoolbox} 
\usepackage{environ}

\newtoggle{includeproofs}

\NewEnviron{conditionalproof}{
  \iftoggle{includeproofs}{
    \begin{proof}
      \BODY
    \end{proof}
  }{}
}
\toggletrue{includeproofs}

\newtoggle{arxiv}
\togglefalse{arxiv}

\usetikzlibrary{matrix, shapes, arrows, positioning}
\graphicspath{ {images_and_files/} {Real-world_Images/} {under_to_over_CG}{smallest_distances}}

\title{A  Framework Linking Chaos Game Representation (CGR) and $k$-mer Frequencies of DNA Sequences}

\author{Haoze He, Lila Kari, Pablo Millan Arias}
\date{University of Waterloo}

\begin{document}
\theoremstyle{definition}
\newtheorem{definition}{Definition}[section]
\newtheorem{proposition}{Proposition}
\newtheorem{theorem}{Theorem}[section]
\newtheorem{corollary}{Corollary}[theorem]
\newtheorem{lemma}[theorem]{Lemma}
\newtheorem{remark}{Remark}
\newtheorem{observation}{Observation}

\newcommand{\pablo}[1]{\textcolor{violet}{[Pablo: #1]}}
\newcommand{\haoze}[1]{\textcolor{teal}{[Haoze: #1]}}
\newcommand{\lila}[1]{\textcolor{purple}{[Lila: #1]}}

\maketitle

\begin{abstract}
Chaos Game Representations (CGRs) provide visual representations of DNA sequences as point patterns in a square whose four corners correspond to the  letters $A$, $C$, $G$, and $T$ of the DNA alphabet. CGRs, Frequency Chaos Game Representations (FCGRs), and $k$-mer frequency vectors have been widely used as genomic signatures in alignment-free DNA sequence analysis and classifications, yet their mathematical relationships have not been fully formalized. This paper establishes a unified mathematical framework linking these three representations. We prove that the FCGR of order $k$  of a DNA sequence is mathematically equivalent both to a discretization of its CGR at resolution $2^k \times 2^k$, 
 and to its $k$-mer frequency vector.
 We further characterize the correspondence between symmetry transformations
of CGRs and permutations of the DNA alphabet acting on the underlying DNA
sequences. As a consequence, we show that if two DNA sequences each avoid exactly one $k$-mer, and their CGRs are related by such a symmetry transformation, then their avoided $k$-mers are related by the corresponding permutation.
Finally, we show how to construct a synthetic DNA sequence whose
$k$-mer composition approximates a target $k$-mer composition satisfying  marginal balance constraints. We give an explicit error bound and
show that any prescribed accuracy can be achieved when the sequence length is sufficiently large. 
Overall, these results provide a rigorous mathematical framework unifying CGR geometry,
FCGRs, $k$-mer frequency vectors, and the constructive generation of DNA
sequences from target $k$-mer count vectors, with quantitative approximation guarantees.
\end{abstract}

\noindent
{\bf Math Subject Classification:} 92D20 — Protein sequences, DNA sequences, 92-08 — Computational methods for problems pertaining to biology, 92B05 — General biology and biomathematics.\\


\section{Introduction}

The increased availability of complete genome sequences has motivated a paradigm shift in comparative genomics, from sequence alignment-based analyses to alignment-free analyses based  on sequence composition patterns \cite{Zielezinski_AF, cgr_systematic_review_DeLaFuente}.  The observation of different structural patterns in DNA sequences dates back to 1990, when  Jeffrey applied concepts from chaotic dynamics to DNA sequences and introduced Chaos Game Representations (CGR)  of DNA sequences \cite{CGR}. A CGR is visualized within a square, with each of the four vertices labelled by one of the  nucleotides (letters of the DNA alphabet)  $A$, $C$, $G$, or $T$. The plotting process follows a simple iterative procedure: the first  point is the center of the square; reading the DNA sequence from left to right, each nucleotide is  plotted at the midpoint between the previously plotted point and the vertex representing the current nucleotide.

The appearance of interesting geometric patterns in CGRs  of real DNA sequences, such as fractals and parallel lines, motivated further research in the field \cite{Jeffrey1992, dutta1992, Hill1992, goldman1993}.
Oliver et al.\cite{oliver1993} proposed discretizing CGRs by partitioning the
unit square into a $(2^k\times2^k)$ grid and counting the CGR points within
each cell. Throughout this paper, we refer to these discretized
representations as Frequency Chaos Game Representations (FCGRs). In
\cite{oliver1993}, it was further suggested that the count in each cell equals
the frequency of the corresponding $k$-mer in the DNA sequence. Hao~\cite{hao2000} independently introduced $k$-frames, a class of
self-similar fractals that similarly map each $k$-mer to a cell of
the unit square using the Kronecker product.


\begin{figure}[!tph]
    \centering
    \begin{subfigure}[b]{0.24\linewidth}
        \centering
        \includegraphics[width=\linewidth]{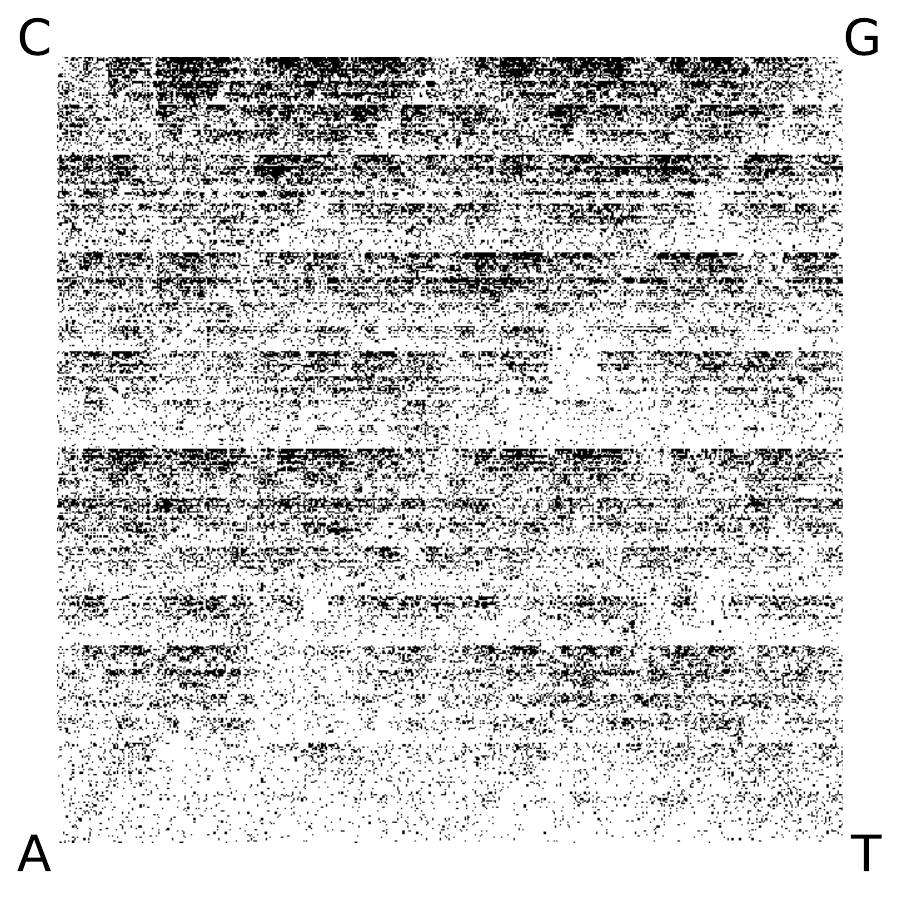}
        \caption{}
        \label{fig:pseudomona_CGR}
    \end{subfigure}
    \hspace{10 pt}
    \begin{subfigure}[b]{0.24\linewidth}
        \centering
        \includegraphics[width=\linewidth]{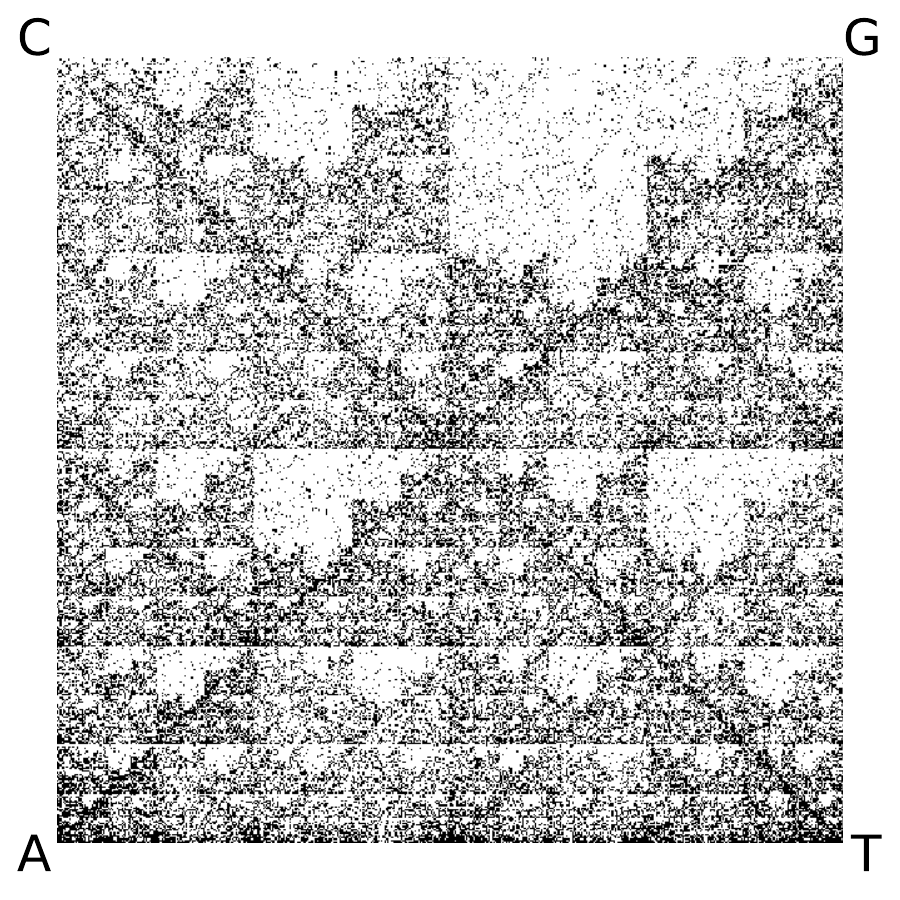}
        \caption{}
        \label{fig:human_cgr}
    \end{subfigure}
    \hspace{10 pt}
    \begin{subfigure}[b]{0.24\linewidth}
        \centering
        \includegraphics[width=\linewidth]{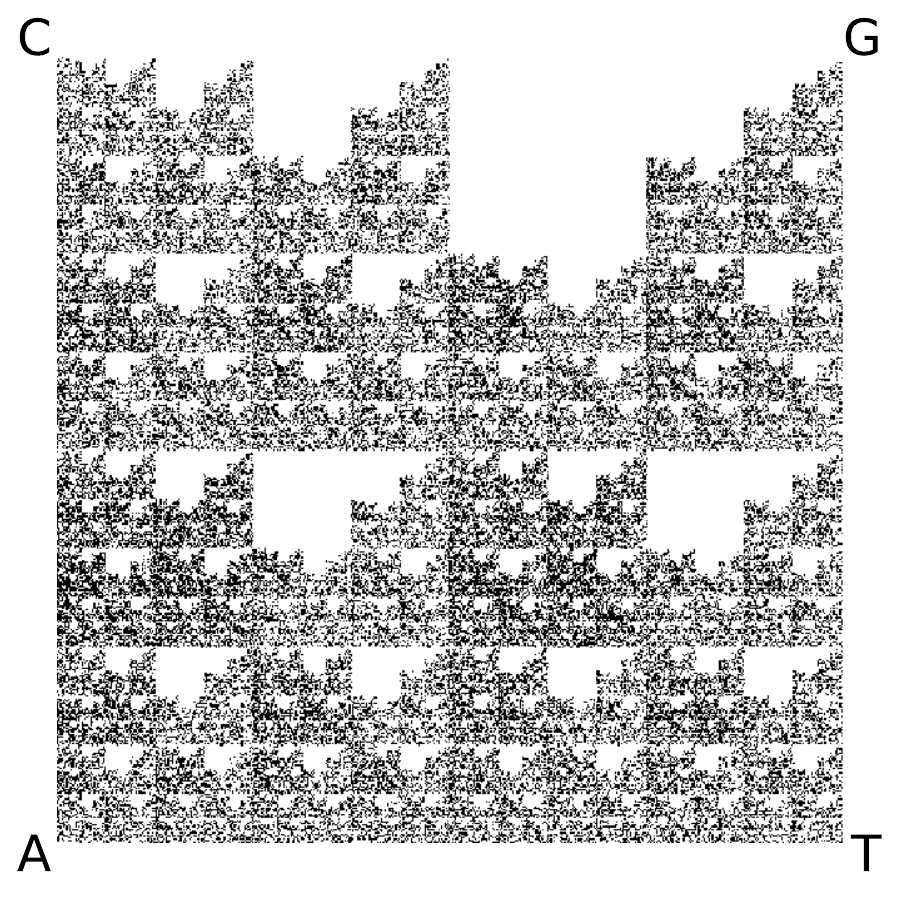}
        \caption{}
        \label{fig:GC_underrepresentation}
    \end{subfigure}
    \caption{(a) CGR of a 100,000 bp  DNA sequence randomly extracted from the genome of \textit{Pseudomonas aeruginosa} PAO1 (RefSeq NC\_002516.2);  (b) CGR of a 100,000 bp DNA sequence randomly selected from human chromosome 4 (GRCh38.p14 primary assembly, RefSeq NC\_000004.12);  (c) CGR of a computer-generated DNA sequence that is random in all other aspects except that the dinucleotide GC is absent.}
\vspace{-5mm}
\end{figure}

Independent of CGR research, Karlin and Burge \cite{signature_pops} introduced the notion of
a genomic signature as a numerical characteristic that is more
similar among genomes of closely related organisms than among distant ones, proposing dinucleotide relative abundance profiles (DRAP) as a primary example. Subsequently, Deschavanne et al.\cite{cgr-deschavanne} identified both
CGRs and FCGRs as genomic signatures and showed that FCGRs are
more similar within a genome than between genomes. As illustrated in
Figures~1(a) and~1(b), the CGRs of DNA fragments from
\emph{P.~aeruginosa} and \emph{H.~sapiens} chromosome~4 exhibit markedly different visual
patterns. Wang et al.~\cite{wang2005} later generalized DRAP to FCGRs of
arbitrary orders $k \geq 1$, showing that higher-order FCGRs capture sequence
features beyond those represented by DRAP.


CGRs, FCGRs, and $k$-mer frequency vectors have been widely used as
genomic signatures in alignment-free sequence analysis, and 
applied to taxonomic classification
\cite{Randhawa_taxonomic_classification_covid19, cgr-kari-karamicahlis, Joseph2006, LochelHeider2021, Rizzo2016}, clustering \cite{millan_arias_delucs_2022, Alipour2024}, and phylogenetic
analysis \cite{Hoang2016, Sengupta2020, Lichtblau2019}. Similarly, distance measures based on
$k$-mer frequency vectors serve as robust proxies for evolutionary
relatedness and are widely used in comparative genomics \cite{Zielezinski_AF, Solis-Reyes-kameris, AFBenchmark, CART}.


Despite the interchangeable use of CGRs, FCGRs, and $k$-mer frequency vectors in many applications  (\cite{AvilaCartes2023, millan_arias_delucs_2022, cgr_systematic_review_DeLaFuente}), a unified rigorous mathematical
treatment of their interconnections is still missing. In this work, we establish a mathematical framework that rigorously links these genomic signatures. The main contributions of this paper are  to {\it (i)} characterize the correspondence between symmetry transformations of a CGR and nucleotide permutations of the underlying DNA sequence (Section \ref{sec:cgr}), {\it (ii)} prove, for a given  DNA sequence,  the mathematical equivalence between its CGR discretized at resolution 
$(2^k \times 2^k)$, its Frequency Chaos Game Representation (FCGR) of order $k$, and its $k$-mer counts (Section \ref{sec:fcgr}), and {\it (iii)} use De Bruijn multigraphs to construct synthetic DNA sequences whose
empirical $k$-mer distributions approximate the normalized distributions
induced by target $k$-mer count vectors satisfying marginal balance
constraints, with explicit error bounds (Section~\ref{sec:k_mer_freq}).
We  finally note that this article is a substantially revised and mathematically strengthened version of \cite{he2025}, with corrected definitions and arguments, and a new rigorous proof of the synthetic DNA sequence construction result with explicit quantitative bounds.

\subsection{Notation}
Throughout this paper, the DNA alphabet  will be denoted by
$ \Sigma = \{A, C, G, T\}$, and $\mathbb{N}= \{0, 1, \ldots\}$.   The cardinality of a set $A$ will be denoted by card$(A)$. A non-empty word (string) over $\Sigma$, $w = a_1 a_2 ... a_n$, $n \geq 1$,  is a concatenation of letters $a_i\in \Sigma$, $1\leq i \leq n$. The empty word is denoted by  $\lambda$, by  $\Sigma^+$ we denote the set of all non-empty words over $\Sigma$,  and $\Sigma^* = \Sigma^+ \cup \{\lambda\}$, while for $k \geq 1$ we have that $\Sigma^k$ is the set of words of length $k$ over $\Sigma$. The length of a word $w$ is denoted by $|w|$, and $|\lambda| = 0$. For a given $k \geq 1$, a word $w \in \Sigma^k$ will be called a $k$-mer.  The number of occurrences of the $k$-mer $w$ in the DNA sequence $s$ will be denoted by $occ(s,w)$.  
For a word $w \in \Sigma^+$ with $|w|\geq k$ we  denote by $\operatorname{sub}_k(w)$ the set of all subwords of length $k$ in the word $w$, and  we denote by
$\operatorname{Pref}_k(w)$ and $\operatorname{Suff}_k(w)$ its prefix and
suffix of length $k$, respectively.

\section{CGR Symmetries and DNA Letter Permutations}\label{sec:cgr}
{This section establishes two fundamental connections between DNA sequences and their CGRs. Theorem~\ref{theorem1} characterizes the correspondence between symmetry transformations of a CGR and nucleotide permutations in the underlying DNA sequence. Theorem~\ref{theorem2} shows that, if one CGR is obtained from another by such a symmetry transformation and the two underlying DNA sequences each avoid exactly one $k$-mer, then the avoided $k$-mers are mapped to one another by the associated nucleotide permutation.



\begin{definition}[CGR square]\label{def:cgr_sqr}
    A  CGR square is the square centred at the origin 
    \[\{(x,y)|\; -1 \leq x \leq 1, -1 \leq y \leq 1\}\]
    with corners $(-1,-1), (-1,1), (1,1), (1,-1)$, each labelled by the labelling function $label: \Sigma \longrightarrow \mathbb{Z}^2$  
\[
label(A) = (-1,-1),  label(C) = (-1,1), label(G) = (1, 1),  label(T) = (1,-1)
\]
\end{definition}

Note that the CGR square defined above has a side length of 2, whereas the CGR square defined in~\cite{Jeffrey1992} is a unit square with side length 1.

\begin{definition}[CGR representation of a DNA sequence]\label{def:CGR} 
Let  $n \geq 1$ and let $s  = a_1 a_2 ... a_n$ be a sequence of length $n$ over the DNA alphabet $\Sigma$. The CGR representation  of the sequence $s$ is the  set of points $CGR(s) = \{p_0, p_1, ..,p_n\} \subseteq \mathbb{Q}^2$ whose  coordinates  are defined recursively  by  
$$p_0 = (x_0, y_0)=(0,0), \mbox{ and }  
p_i = \frac{p_{i-1} + label(a_i)}{2} \mbox{ for all }  1 \leq i \leq n.$$ 
\end{definition}

The {\it dihedral group} \cite{Abstractalgebra} of degree 4 and order 8 is the symmetry group of a square
$D_{8}=\left\{e, r, r^{2}, r^{3}, s, s r, s r^{2}, s r^{3}\right\}$,  where $r$ is a counterclockwise rotation by $\pi/2$ and  $s$ is a reflection about a horizontal axis bisecting the square. 
The symmetries of the  axis-aligned CGR square, centered at the origin, can be represented by  $(2 \times 2)$  {\it signed permutation matrices}, acting on the plane by multiplication on column vectors of coordinates  $\begin{bmatrix} x \\y
\end{bmatrix}$. The group composition operation is represented as matrix multiplication.




\begin{definition}
\label{definition2.3}
Let $n \geq 1$ and $u,w\in\Sigma^n$, with corresponding CGR points
$q_0,\ldots,q_n$ and $p_0,\ldots,p_n$, respectively, and let
$h\in D_8$ be a symmetry of the square. We write
\[
CGR(u)=h\cdot CGR(w)
\]
iff $ q_i=h\cdot p_i$
for every $0\leq i\leq n.$
\end{definition}


Consider a permutation $\sigma: \Sigma \rightarrow \Sigma$  of the letters in the DNA alphabet $\Sigma$. Such a permutation $\sigma$ can be extended to a morphism $\sigma: \Sigma^* \rightarrow \Sigma^*$  by defining $\sigma(\lambda) = \lambda$ and  by the morphism property  whereby   $\sigma(uv) = \sigma(u) \sigma(v)$ for all $u, v \in \Sigma^*$.
We now explore the relationships between  such morphisms applied to a  DNA sequence, and  symmetry transformations in $D_8$ applied to its CGR.

\begin{definition}
\label{defi_morph}
Let $S$ be the following set of eight permutations extended to morphisms  on $\Sigma^*$:
$$ S = \{(),(A, T, G, C),(A, G)(C, T),$$
$$(A, C, G, T),(A, C)(G, T),(C, T),(A, T)(C, G),(A, G)\}$$ 
\end{definition}

In Definition \ref{defi_morph}, in the customary cyclic notation, $()$ denotes the identity permutation on $\{A, C, G, T\}$,  and, e.g., $(A, T, G, C)$ denotes a circular permutation that maps $A$ to $T$, $T$ to $G$, $G$ to $C$, and $C$ to $A$.  Note also that $S$ is a subset of  $S_4$, the set of all 24 permutations of $\{A, C, G, T\}$.
\begin{definition}\label{def:f}
Let $D_8$ be the
dihedral group of order $8$. Define the function $f : D_8 \rightarrow S$ by
\begin{align*}
f(e)     &= (),           & f(r)      &= (A, T, G, C),  & f(r^{2})  &= (A, G)(C, T),  & f(r^{3})  &= (A, C, G, T), \\
f(s)     &= (A, C)(G, T), & f(sr)     &= (A, G),        & f(sr^{2}) &= (A, T)(C, G),  & f(sr^{3}) &= (C, T).
\end{align*}
\end{definition}
Note that $S$ is a subgroup of
$S_4$, and  that $f$ is a group isomorphism from $D_8$ onto $S$~\cite{Abstractalgebra}.}
The following theorem proves that, if a CGR is  the image of another CGR via one of the symmetry transformations in $D_8$, then their originating DNA sequences are connected by one of the letter permutations in $S$.

\begin{theorem}
\label{theorem1}
Let $u, w \in \Sigma^n$  be two DNA sequences of length $n$, and let  $\sigma \in S$ be one of the permutations in $S$.  Then  $u = \sigma(w)$ if and only if  $CGR(u) = f^{-1}(\sigma)\cdot CGR(w)$.
\end{theorem}

\begin{proof}
Let $h=f^{-1}(\sigma)$. Checking the eight listed symmetries on the four
labelled corners in Definition~\ref{def:cgr_sqr} gives
\begin{equation}
\label{eq:labels}
 g\cdot label(b)=label\bigl(f(g)(b)\bigr)
 \qquad\text{for all }g\in D_8\text{ and }b\in\Sigma.
\end{equation}
For example, if $g=r$ and $b=A$, then
$r\cdot label(A)=r\cdot(-1,-1)=(1,-1)=label(T)$, while
$f(r)(A)=T$.

Write $w=b_1\cdots b_n$ and $u=a_1\cdots a_n$, and denote their CGR
points by $p_0,p_1,\ldots,p_n$ and $q_0,q_1,\ldots,q_n$, respectively.
Suppose first that $u=\sigma(w)$. Then $a_i=\sigma(b_i)$ for every
$1\leq i\leq n$. We prove by induction on $i$ that
\begin{equation}
\label{eq:h}
 q_i=h\cdot p_i \qquad\text{for every }0\leq i\leq n.
\end{equation}
For $i=0$, this holds because $p_0=q_0=(0,0)$ and
$h\cdot(0,0)=(0,0)$. Let $1\leq i\leq n$ and assume that
$q_{i-1}=h\cdot p_{i-1}$. Since
$a_i=\sigma(b_i)=f(h)(b_i)$, equation~\ref{eq:labels} gives
$label(a_i)=h\cdot label(b_i)$. Moreover, since $h$ is represented by
a matrix, it preserves vector addition and scalar multiplication. Hence

$$ q_i
 =\frac{q_{i-1}+label(a_i)}{2} 
 =\frac{h\cdot p_{i-1}+h\cdot label(b_i)}{2} 
 =h\cdot\frac{p_{i-1}+label(b_i)}{2}
  =h\cdot p_i.$$
Thus equation~\ref{eq:h} holds for every $0\leq i\leq n$, and therefore
$CGR(u)=h\cdot CGR(w)$.

Conversely, suppose that $CGR(u)=h\cdot CGR(w)$. By Definition~\ref{definition2.3},
$q_i=h\cdot p_i$ for every $1\leq i\leq n$; the equality also holds
for $i=0$, since $p_0=q_0=(0,0)$. Using again that $h$ is represented
by a matrix, for every $1\leq i\leq n$ we obtain
$$
label(a_i)
 =2q_i-q_{i-1} 
 =h\cdot(2p_i-p_{i-1}) 
 =h\cdot label(b_i) 
 =label\bigl(f(h)(b_i)\bigr)
  =label\bigl(\sigma(b_i)\bigr),$$
where the first and third equalities follow from the recursive definition
of the CGR. Since $label$ is injective, $a_i=\sigma(b_i)$ for every
$1\leq i\leq n$. Consequently, $u=\sigma(w)$.
\end{proof}

\begin{figure}[htbp]
  \centering
  \setlength{\tabcolsep}{1pt}\renewcommand{\arraystretch}{0}
  \begin{tabular}{cccc}
    \subcaptionbox{\scriptsize$e\; \leftrightarrow ()$}[.20\linewidth]{\includegraphics[width=\linewidth]{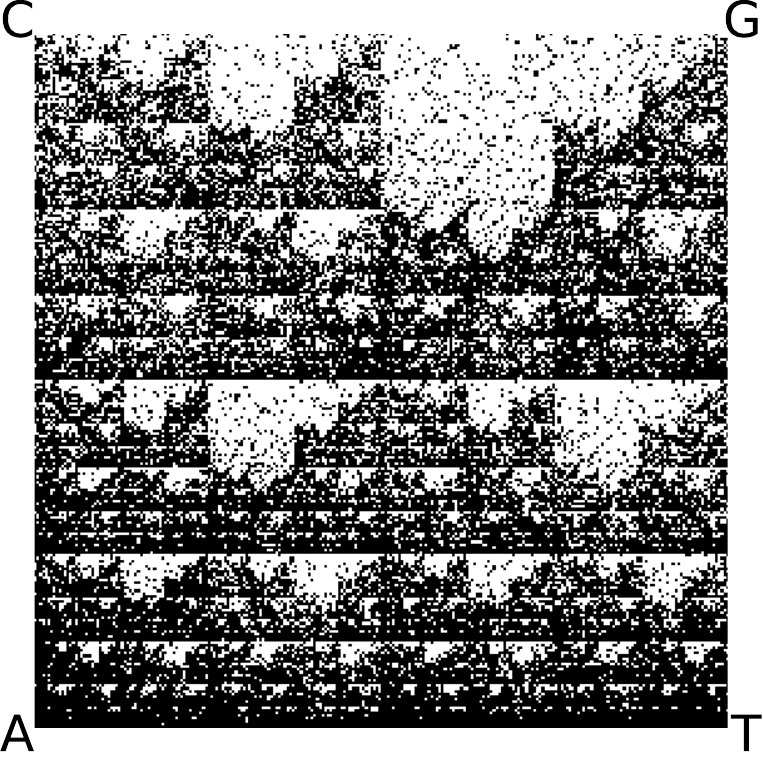}} &
    \subcaptionbox{\scriptsize$r\;\leftrightarrow (A\,T\,G\,C)$}[.20\linewidth]{\includegraphics[width=\linewidth]{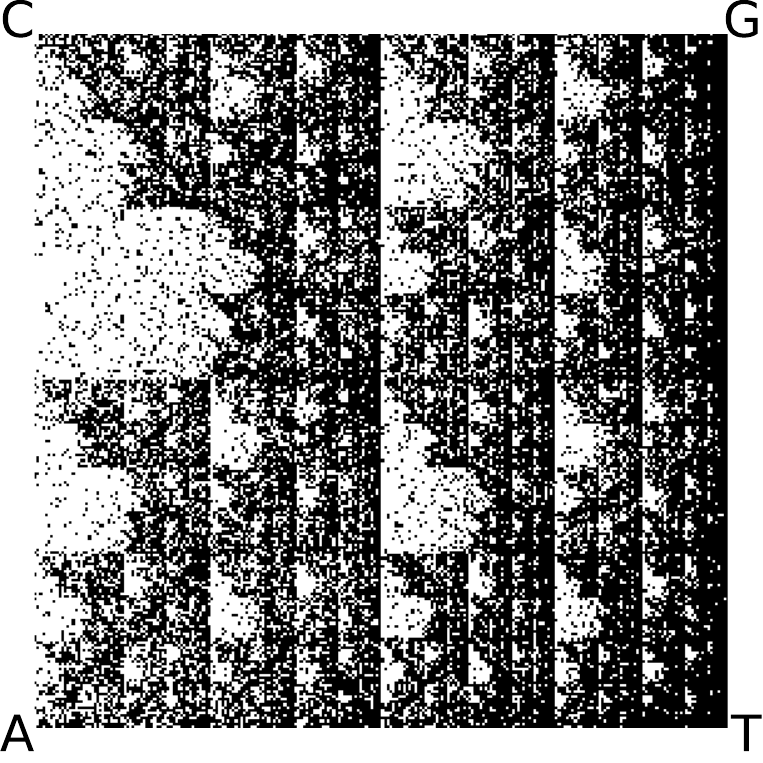}} &
    \subcaptionbox{\scriptsize$r^{2}\; \leftrightarrow (A\,G)(C\,T)$}[.20\linewidth]{\includegraphics[width=\linewidth]{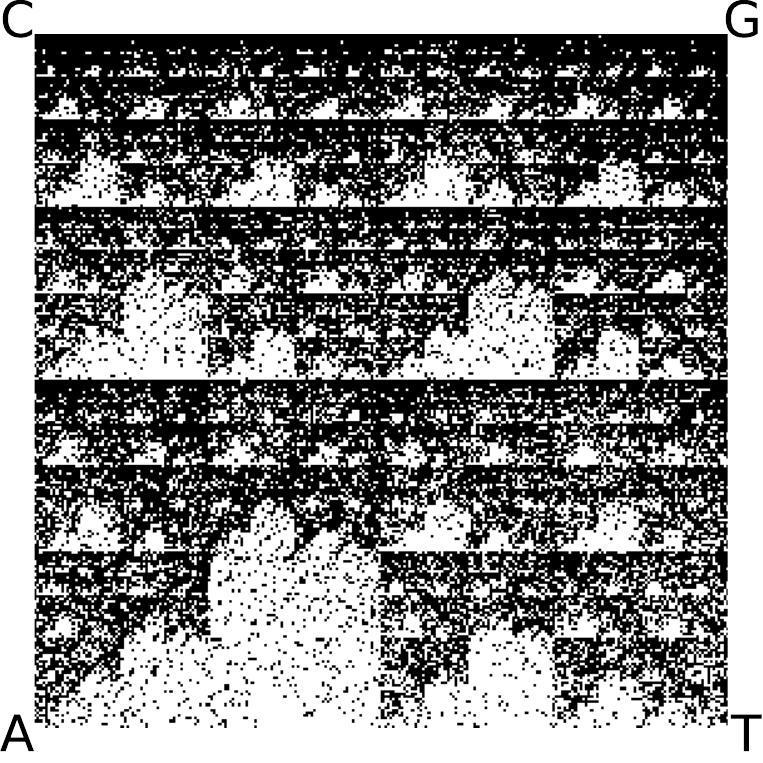}} &
    \subcaptionbox{\scriptsize$r^{3}\;\leftrightarrow (A\,C\,G\,T)$}[.20\linewidth]{\includegraphics[width=\linewidth]{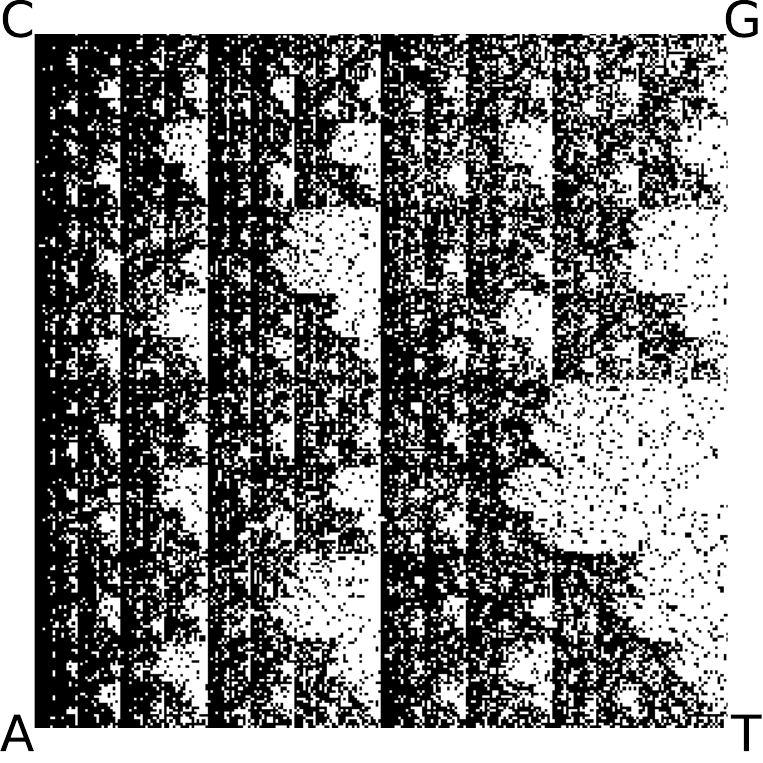}}\\
    \subcaptionbox{\scriptsize$s\;\leftrightarrow (A\,C)(G\,T)$}[.20\linewidth]{\includegraphics[width=\linewidth]{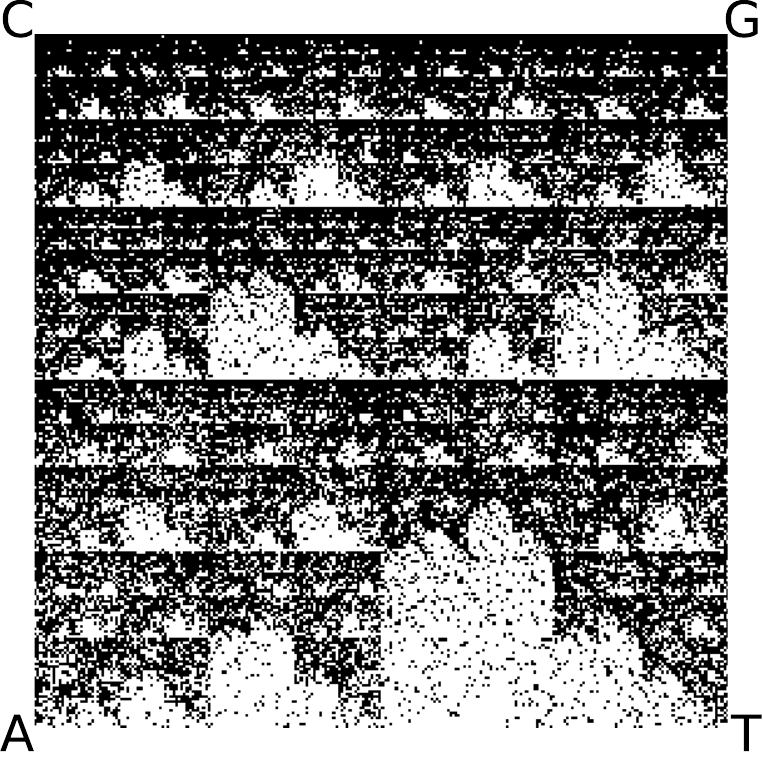}} &
    \subcaptionbox{\scriptsize$sr\; \leftrightarrow (A\,G)$}[.20\linewidth]{\includegraphics[width=\linewidth]{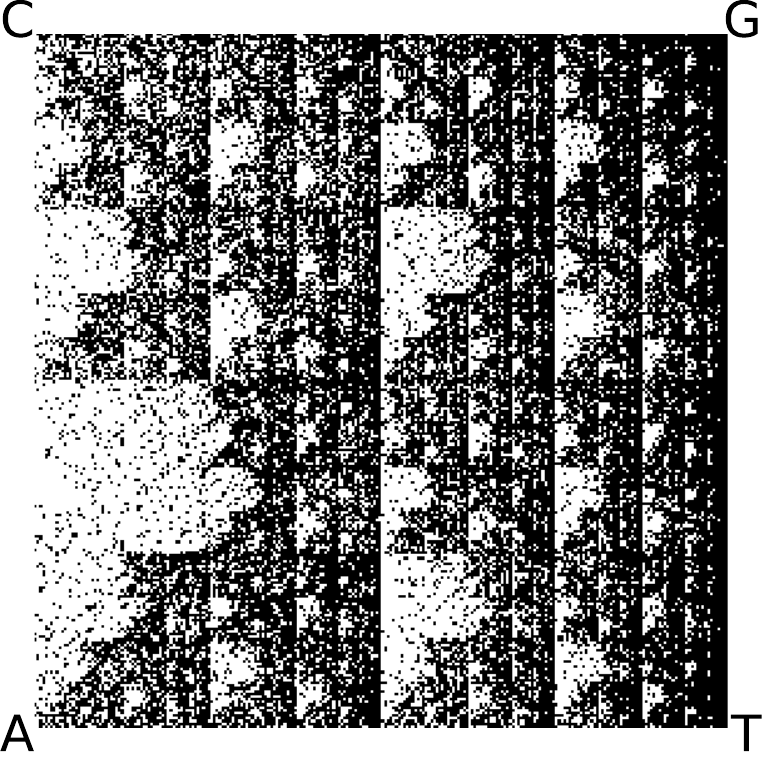}} &
    \subcaptionbox{\scriptsize$sr^{2}\; \leftrightarrow (A\,T)(C\,G)$}[.20\linewidth]{\includegraphics[width=\linewidth]{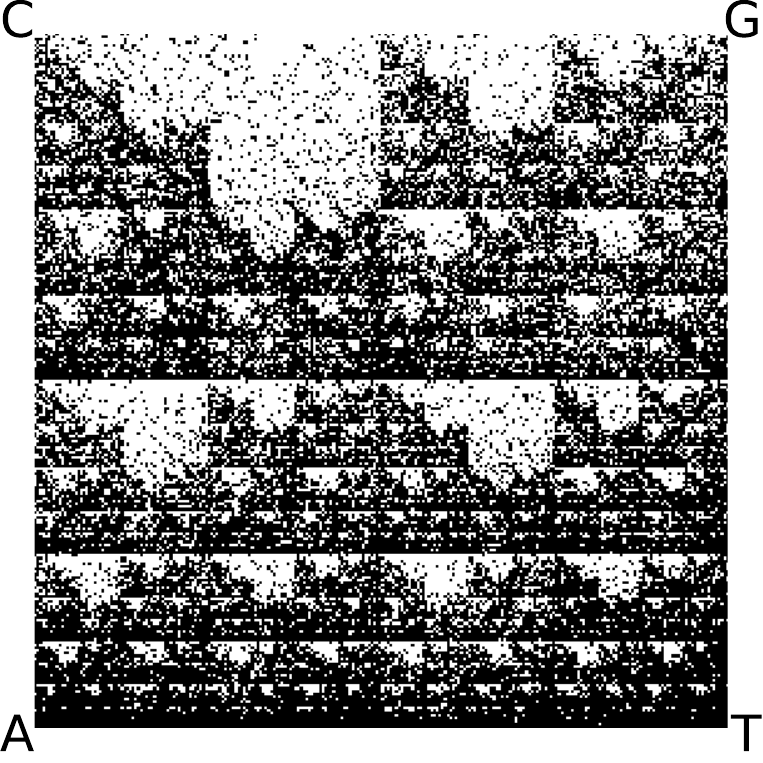}} &
    \subcaptionbox{\scriptsize$sr^{3}\; \leftrightarrow (C\,T)$}[.20\linewidth]{\includegraphics[width=\linewidth]{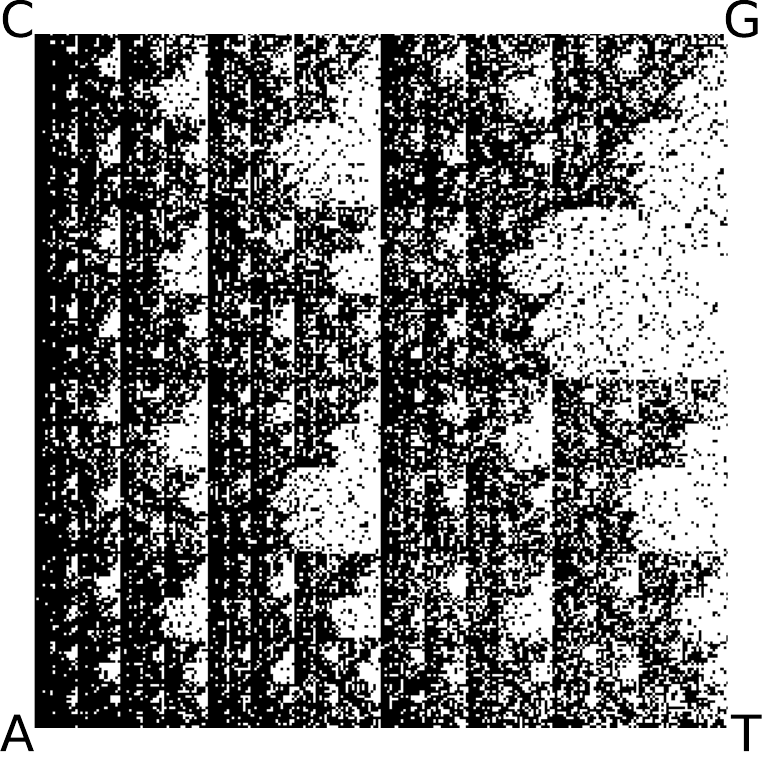}}
  \end{tabular}
  \caption{Visualization of the mapping $f: D_8 \rightarrow S$,  between the symmetries of the dihedral group $D_8$ and the  eight elements of  the permutation group $S_{4}$ acting on $\{A,C,G,T\}$ defined in Definition \ref{defi_morph}.  Panels (a) to (h) show Chaos Game Representations of a 100\,kb randomly selected fragment from human chromosome 4 (GRCh38.p14, RefSeq NC\_000004.12) after applying the indicated nucleotide permutation.}
  \label{fig:cgr-permutations}
\end{figure}

By Theorem \ref{theorem1}, CGRs of DNA sequences are closed under the action of $D_8$.  Figure \ref{fig:cgr-permutations}  illustrates the correspondence between CGR symmetries and nucleotide permutations.


\begin{corollary}
\label{cor:closure_of_GR}
    Given $n \geq 1$, a word   $u\in\Sigma^n$ and   a symmetry transformation $h \in D_8$,  there exists a word $w \in \Sigma^n$    such that  $CGR(w) = h \cdot CGR(u)$. Constructively, this word can be computed as $w = f(h) (u) $, with $f: D_8 \to S$  as defined earlier. 
\end{corollary}



A DNA sequence $s$ is said to {\it avoid a word $w$} if $s$ contains no occurrence of $w$ as a subword. Avoided $k$-mers are closely related to visually distinctive CGR patterns; for example, avoiding the dinucleotide GC  in a random sequence (Figure ~\ref{fig:GC_underrepresentation}) produces the same ``double-scoop'' pattern seen in human DNA (Figures~\ref{fig:human_cgr}).
Given two DNA sequences that each avoid exactly one $k$-mer, Theorem \ref{theorem2} shows that if their CGRs are related by a symmetry transformation, then their avoided $k$-mers are related by the corresponding nucleotide permutation.


 

\begin{theorem}
\label{theorem2}
Let  $n \geq 1$ and $w,u\in\Sigma^n$  be two DNA words, each avoiding exactly one
$k$-mer ($k < n$) denoted by $\alpha$ and $\beta$ respectively, that is,  $sub_k(w) = \Sigma^k \backslash\{ \alpha \}$ and $sub_k(u) = \Sigma^k \backslash\{ \beta \}$. Then, for any permutation morphism $\sigma\in S$, we have that $CGR(u) = f^{-1}(\sigma) \cdot   CGR(w)$ implies  $\beta = \sigma(\alpha)$.
\end{theorem}
\begin{conditionalproof}
Let $\sigma \in S$ be one of the permutation morphisms in $S$.  Since $CGR(u) = f^{-1}(\sigma)  \cdot CGR(w)$, by Theorem \ref{theorem1}  we have $u =\sigma(w)$.
For a set $A \subseteq \Sigma^*$,  define $\sigma(A) = \{\sigma(a) : a \in A\}$. Since $\sigma$ is a morphism it follows that  $sub_{k}(u) = sub_{k}(\sigma(w)) = \sigma(sub_k(w))$. We now show  that $\beta = \sigma(\alpha)$.  We have that
$$sub_{k}(u) = \Sigma^k \setminus 
\{\beta \} = sub_{k}(\sigma(w)) 
= \sigma(sub_k(w)) = \sigma(\Sigma^k \setminus \{\alpha \})$$

\noindent
Since $\sigma \in S$ is a permutation of the letters of $\Sigma$, we have that  $\sigma(\Sigma^k) = \Sigma^k$, and   $\sigma(\Sigma^k \setminus \{\alpha \}) = \Sigma^k \setminus \{\sigma(\alpha) \}$. Together with the above equalities, this implies $\beta = \sigma(\alpha)$. 


\end{conditionalproof}




\section{\label{sec:fcgr}From CGR Discretization to FCGR$_k$ and $k$-mer Counts}


Let $s\in\Sigma^n$ be a DNA sequence and let $1\le k\le n$.
This section establishes the mathematical equivalence between the
discretization of $CGR(s)$ at resolution $2^k\times2^k$, the matrix $FCGR_k(s)$,
and the corresponding $k$-mer counts of the sequence $s$. Proposition~\ref{prop:correspondence} establishes the correspondence between
$k$-mers and the grid cells of the $2^k\times2^k$ discretization, while
Theorem~\ref{thm:main_thm_fcgr} and Corollary~\ref{corollary:cgr2fgr}
show that $FCGR_k(s)$ can be computed either by discretizing $CGR(s)$
at resolution $2^k\times2^k$, or by directly counting $k$-mers in $s$.

\begin{definition}[grid cell of order $k$]
\label{def:cell_res_k}
Let $k\geq 1$ and $0\leq i,j\leq 2^k-1$. Define
\begin{equation}
\label{eq:center_subsquare}
x_j=-\frac{2^k-1}{2^k}+\frac{j}{2^{k-1}},
\qquad
y_i=\frac{2^k-1}{2^k}-\frac{i}{2^{k-1}}.
\end{equation}
$cell_k(i,j)$ is called the {\it grid cell of order $k$ in row $i$ and column $j$} and is defined as
\[
cell_k(i,j)
=
\left\{
(x,y)\in \mathbb{R}^2
\;\middle|\;
x_j-\frac{1}{2^k}<x<x_j+\frac{1}{2^k},
\quad
y_i-\frac{1}{2^k}<y<y_i+\frac{1}{2^k}
\right\}.
\]

\end{definition}
In the definition above, the point $(x_j,y_i)$ is the center of $cell_k(i,j)$, where $i$ is the row index, counted from top to bottom, and $j$ is the column index,
counted from left to right. The cells are pairwise disjoint open squares
of side length $\frac{1}{2^{k-1}}$. Their closures cover the CGR square
and are arranged in $2^k$ rows and $2^k$ columns. Thus, discretizing a
CGR using these cells produces an image of resolution $2^k\times 2^k$.
        We can now define the Frequency Chaos Game Representation of order $k$  of a DNA sequence.
\begin{definition}[FCGR of order $k$, of a sequence $s$]\label{def:grid_def}
Let $k\geq 1$ and $n\ge  k$. A Frequency Chaos Game Representation of order $k$, of a sequence $s \in \Sigma^n$,  is a matrix $FCGR_k(s) \in \mathbb{N}^{2^k \times 2^k}$  whereby 
$$FCGR_k(s)(i, j) = \text{card}\left(CGR(s) \cap cell_k(i, j)\right), \text{ for all } 0\leq i, j\leq 2^k-1.$$
\end{definition}

Note that  Definition \ref{def:grid_def}  of  $FCGR_k(s)$ defines it as the  discretization of $CGR(s)$ at resolution $2^k \times 2^k$. Theorem \ref{thm:main_thm_fcgr} will  show that the  $CGR(s)$ count of each cell at this resolution equals the number of occurrences of a unique $k$-mer in $s$.



\begin{definition}\label{def:last_cgr_point}
Let $n \ge 1$ and $s \in \Sigma^n$.  The last point of $CGR(s) = \{p_0, p_1,\ldots,p_n\}$,   the CGR representation of $s$, is defined as    $p_{last}(s) = p_n$. For the empty word, define  $p_{last}(\lambda) = p_0 = (0, 0)$.
\end{definition}


 Let  $p_{last}(w) = (x_w, y_w) $ be the last point in  $CGR(w)$ of a word $w=a_1 a_2 ... a_k$, where $k \geq 1$,  and assume that $label(a_l) = (x_l, y_l)$ for all $1\leq l \leq k$.  By the definition of $CGR(s)$, it is easy to see that 
 \begin{equation}\label{eq:P_last(w)}
   x_w = \frac{\Sigma_{l=1}^k x_l \cdot 2^{l-1}}{2^k}, \quad y_w = \frac{\Sigma_{l=1}^k y_l \cdot  2^{l-1}}{2^k}. 
 \end{equation}
As observed in \cite{Hoang2016},  distinct sequences $s_1 \neq s_2 \in \Sigma^+$ have distinct last  points $p_{last}(s_1) \neq p_{last}(s_2)$ in their respective CGR representations. 

\begin{definition}[CGR cell associated with a $k$-mer $w$]\label{def:cell_of_k_mer}
    Let $k\geq 1$,  let $w$ be a $k$-mer in $\Sigma^k$, and let $p_{last}(w) = (x_w,y_w)$ be the last point of  $CGR(w)$.
    The {\it CGR cell associated with the $k$-mer  $w$} is
    \[c(w) = \left\{(x,y) \in \mathbb{R}^2|\;\;\;  x_w - \frac{1}{2^{|w|}}< x < x_w + \frac{1}{2^{|w|}},\;\;\;\; y_w -\frac{1}{2^{|w|}} <y < y_w + \frac{1}{2^{|w|}}\right\}.\]
\end{definition}

\begin{figure}[!h]
\centering
\hspace*{-10pt}
\begin{subfigure}[b]{0.46\linewidth}
        \begin{tikzpicture}
\begin{axis}[
width=1.37\linewidth,
axis lines=middle,
grid=both,
ymin=-1.2,
ymax=1.2,
yticklabel style={font=\tiny},
minor tick num=1,
xmin=-1.2,
xmax=1.2,
xticklabel={ },
xticklabel style={font=\tiny}
]
\addplot[color=black,dashed,thick,mark=*, mark options={fill=white}] 
    coordinates {
         (-1,-1)
         (-1,1)
         (1,1)
         (1,-1)
         (-1,-1)
        }; 
\node [above right] at (axis cs:  -1, -1) {$A$};
\node [below right] at (axis cs:  -1, 1) {$C$};
\node [below left] at (axis cs:  1, 1) {$G$};
\node [above left] at (axis cs:  1, -1) {$T$};
\addplot[color=blue,solid,thick,mark=*, mark options={fill=black}] 
    coordinates {
         (0,0)
         (-0.5,-0.5)
         (-0.75, 0.25)
         (0.125, 0.625)

        };

\addplot [
        thick,
        dashed,
        color=black,
        fill=green, 
        fill opacity=0.25
    ] 
    coordinates {
         (0,0.5)
         (0.25,0.5)
         (0.25, 0.75)
         (0.0, 0.75)
        (0,0.5)
        };
\node [below right] at (axis cs:  0, 0) {$P$};
\node [below] at (axis cs:  -0.5, -0.5) {$P_A$};
\node [left] at (axis cs:  -0.75, 0.25) {$P_{AC}$};
\node [above] at (axis cs:  0.125, 0.625) {$P_{ACG}$};

\end{axis}
\end{tikzpicture}
        \caption{}
        \label{fig:cell_of_k_mer}
    \end{subfigure}
    \hspace{10pt}
    \begin{subfigure}[b]{0.46\linewidth}
        \centering
        \includegraphics[width=1.0\linewidth]{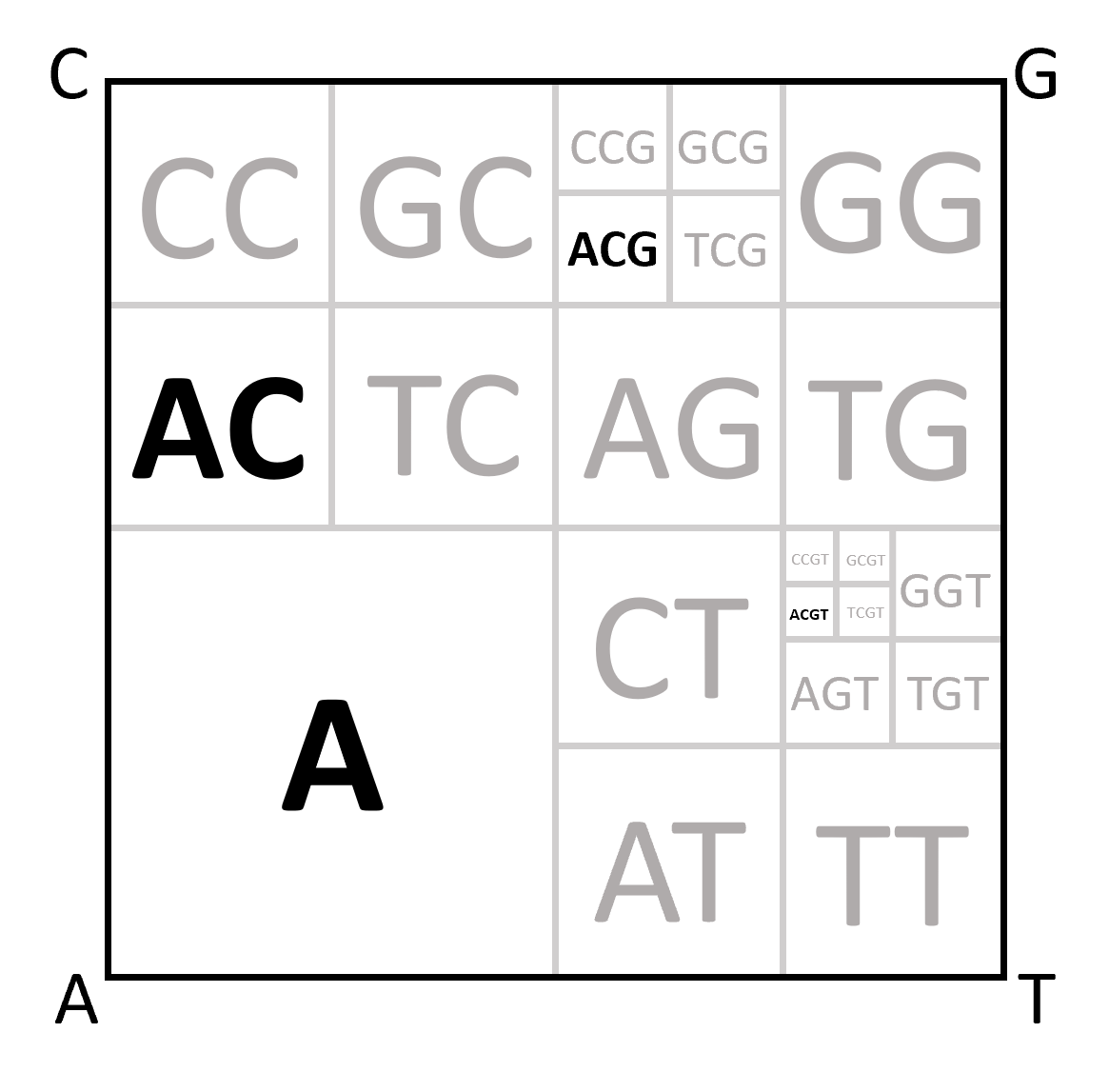}
        \vspace*{-12 pt}
        \caption{}
        \label{fig:cell_structure}
    \end{subfigure}
\caption{
         {\bf (a)} The cell $c(ACG)$ associated with the $3$-mer ACG is marked in green. Its center $P_{ACG}$ coincides with $p_{last}(ACG)$, the last point in the CGR representation of $ACG$. {\bf (b)} Illustration of the hierarchical structure of CGR cells described by Lemma   \ref{lem:inclusion} and Proposition~\ref{prop:cell_hierarchy}  (adapted from~\cite{LochelHeider2021}). }

\vspace{-5mm}
\end{figure}

Figure \ref{fig:cell_of_k_mer} illustrates  $c(ACG)$, the CGR cell associated with the 3-mer ACG. Its center is $p_{last}(ACG)$. Note that CGR cells associated with distinct $k$-mers of the same length
are disjoint.


     


The following result now establishes the correspondence between  grid cells of order $k$  (Definition~\ref{def:cell_res_k}) and   CGR cells associated with a $k$-mer  (Definition~\ref{def:cell_of_k_mer}). 
\begin{proposition}
\label{prop:correspondence}
Let $k\geq 1$ and let $w=a_1\cdots a_k\in\Sigma^k$, with
$label(a_\ell)=(x_\ell,y_\ell)$ for $1\leq \ell\leq k$.
Then there is a unique grid cell $cell_k(i,j)$ such that
\[
c(w)=cell_k(i,j),
\]
where
\begin{equation}\label{eq:index}
j=
\frac{2^k-1+\sum_{\ell=1}^k x_\ell 2^{\ell-1}}{2},
\qquad
i=
\frac{2^k-1-\sum_{\ell=1}^k y_\ell 2^{\ell-1}}{2}.
\end{equation}
\end{proposition}


\begin{conditionalproof}
We start by first observing that,  for a given value of $k$ and  $k$-mer $w$, the size of the CGR cell $c(w)$  is the same as the size of  $cell_k(i,j)$,  a grid cell of order $k$, where $0\leq i, j \leq 2^{k}-1$. Therefore, for a given $k$ and  $k$-mer $w$, what remains is to find indices  $0\leq i, j \leq 2^{k}-1$  such that the center $(x_j, y_i)$ of the grid cell $cell_k(i,j)$ coincides with the center $p_{last}(w) = (x_w, y_w)$  of $c(w)$, if such indices  exist.

Let $w=a_1a_2\cdots a_k$ and let  $p_{last}(w)$ be the last point in  $CGR(w)$.

Recall that $p_{last}(w) = (x_w, y_w)$ in \eqref{eq:P_last(w)} is the  center of the $c(w)$. For any indexing $(i,j)$, the center $(x_j,y_i)$ of the $cell_k(i, j)$ is defined by \eqref{eq:center_subsquare}. Letting $(x_w,y_w) =(x_j,y_i)$ leads to
    \[x_w =\frac{\Sigma_{l=1}^k x_l\cdot 2^{l-1}}{2^k} = x_j = -\frac{2^k-1}{2^k} + \frac{j}{2^{k-1}}, \]
    \[ y_w = \frac{\Sigma_{l=1}^k y_l\cdot 2^{l-1}}{2^k} =  y_i = \frac{2^k-1}{2^k} - \frac{i}{2^{k-1}}.  \] 
  
  Solving for $j$ and $i$ gives 
 \[
    j = \frac{2^k-1 + \Sigma_{l=1}^k x_l \cdot 2^{l-1} }{2}, \quad i = \frac{2^k -1 - \Sigma_{l=1}^k y_l\cdot 2^{l-1} }{2},
  \]
  which is \eqref{eq:index} as required. Since  $x_l\in \{-1,1\}$ for all $ l=1,\ldots,k$, we have that $j$ is an integer. Furthermore, the minimum  value of $j$ is achieved when $x_l = -1$  for all $ l=1,\ldots,k$, and its maximum is achieved when  $x_l = 1$  for all $ l=1,\ldots,k$, which leads to $j \in \{0,\ldots,2^k - 1\}$. By a similar reasoning, $i \in \{0,\ldots,2^k-1\}$. Thus, for these values of $i$ and $j$, we have that   $(x_w,y_w)=(x_j, y_i)$. Therefore, the grid cell   $cell_k(i, j)$ equals the CGR cell $c(w)$ associated with the $k$-mer $w$,  since they have the same size and the same center.
    
   
\end{conditionalproof}


Proposition~\ref{prop:correspondence} establishes a bijection between grid cells of
order $k$ and CGR cells associated with $k$-mers.  Since both definitions exclude cell boundaries, it remains to determine
which CGR points may lie on such boundaries. 
Proposition~\ref{prop:boundary} will show that the last CGR point of a sequence of
length at least $k$ does not lie on the boundary of any CGR cell
associated with a $k$-mer.




\begin{lemma}
\label{lem:decom}
Let $k\geq 1$, $u\in\Sigma^*$, and $w\in\Sigma^k$. Then
\[
p_{\mathrm{last}}(uw)
=
\frac{p_{\mathrm{last}}(u)}{2^{|w|}}
+
p_{\mathrm{last}}(w).
\]
\end{lemma}

\begin{conditionalproof}
    By induction on $k$.\\
    \noindent
{\bf Base Case.}  Let $k = 1$, that is, $w = a $, where $a \in \Sigma$. It follows from the definition of CGR that 
\[p_{last}(ua) = \frac{p_{last}(u)}{2} + \frac{label(a)}{2} = \frac{p_{last}(u)}{2} + p_{last}(a).  \]
The same equality holds when $u=\lambda$, since
$p_{\mathrm{last}}(\lambda)=(0,0)$.
\\
\noindent
{\bf Inductive step.}  Assume that the statement holds for an arbitrary $k \geq 1$, and let  $w \in \Sigma^{k+1}$. Then $ w = w' a_{k+1}$ where $w' \in \Sigma^k, a_{k+1} \in \Sigma$. By  I.H., for all {$u \in \Sigma^*$}, we have that the last point $p_{last}(uw')$ of $CGR(uw')$ is
\[ p_{last}(uw')  = \frac{p_{last}(u)}{2^k} + p_{last}(w').\]
The last point $p_{last}(uw)$ of $CGR(uw)$ is

\begin{align*}
    p_{last}(uw) = p_{last}(u w' a_{k+1}) &= \frac{p_{last}(uw')}{2} + \frac{label({a_{k+1}})}{2} \hspace*{1cm} \mbox{ (by definition of CGR)} \\
    &= \frac{p_{last}(u)}{2^{k+1}} + \frac{p_{last}(w')}{2}+ \frac{label({a_{k+1}})}{2} \hspace*{2cm} \mbox{ (by I.H.)}  \\
    &= \frac{p_{last}(u)}{2^{k+1}} + p_{last}(w)  \hspace*{2cm}  \mbox{ (by definition of CGR)}
\end{align*}

\end{conditionalproof}

\begin{proposition}
\label{prop:boundary}
    Let $s$ be a sequence of length $n$ over $\Sigma$, and  let $1\leq k \leq n$. The last point $p_{last}(s)$  of $CGR(s)$ is not on the boundary of a cell $c(w)$  associated with any $k$-mer $w$ in  $\Sigma^k$.  
\end{proposition}

\begin{conditionalproof}
Let $w$ be the suffix of $s$ of length $k$, and write $s=s'w$ with
$s'\in\Sigma^*$. By Lemma~\ref{lem:decom},
\[
p_{\mathrm{last}}(s)
=
p_{\mathrm{last}}(w)
+
\frac{p_{\mathrm{last}}(s')}{2^k}.
\]
Both coordinates of $p_{\mathrm{last}}(s')$ have absolute value
strictly less than $1$: this is immediate when $s'=\lambda$, and
otherwise follows from their representation as finite sums
$\sum_{i=1}^{|s'|}\pm 2^{-i}$.

Writing
$p_{\mathrm{last}}(s)=(x_s,y_s),
p_{\mathrm{last}}(w)=(x_w,y_w),$
we therefore obtain
\[
|x_s-x_w|<2^{-k},
\qquad
|y_s-y_w|<2^{-k}.
\]
Thus $p_{\mathrm{last}}(s)\in c(w)$. Since the CGR cells associated with distinct $k$-mers are pairwise disjoint and open, $p_{\mathrm{last}}(s)$ cannot lie on the boundary of any CGR cell associated with a $k$-mer.
\end{conditionalproof}




Lemma \ref{lem:decom} also serves as an aid in showing the hierarchical nested structure of the CGR cells associated with a $k$-mer $w$.
The next result shows that the CGR cell associated with a word
contains all CGR cells associated with words having it as a suffix.

\begin{lemma}~\label{lem:inclusion}
    {Let $w_1\in \Sigma^*$ and $w_2 \in \Sigma^+$.}   Then $c(w_1 w_2)  \subseteq c(w_2)$.
\end{lemma}
\begin{conditionalproof}
If $w_1=\lambda$, the assertion is immediate. Assume  that
$w_1\in\Sigma^+$.
Let $(x,y) \in  c(w_1w_2)$,  let $p_{last}(w_1w_2) = (x_{w_1 w_2},y_{w_1 w_2})$, $p_{last}(w_1) = (x_{w_1},y_{w_1})$ and let $p_{last}(w_2) = (x_{w_2},y_{w_2})$. Without loss of generality, we consider the $x$-coordinates of all points. By the definition of $c(w_1w_2)$, we have \[-1/2^{|w_1 w_2|} < x-x_{w_1 w_2} < 1/2^{|w_1 w_2|}.\]

By Lemma~\ref{lem:decom},  we have that
    \[ x_{w_1 w_2} = \frac{x_{w_1}}{2^{|w_2|}} +  x_{w_2}.\]
    By replacing $x_{w_1 w_2}$ into the previous  inequality  we obtain
    \[-1/2^{|w_1w_2|} + x_{w_1}/2^{|w_2|}< x-x_{w_2} <   1/2^{|w_1w_2|} + x_{w_1}/2^{|w_2|} .\]
   Since $x_{w_1} \leq \sum_{l=1}^{|w_1|}2^{l-1}/2^{|w_1|} = (2^{|w_1|}-1) / 2^{|w_1|}$, we have 
   
   \[x - x_{w_2} < 1/2^{|w_1w_2|} + x_{w_1}/2^{|w_2|} \leq (2^{|w_1|}-1) /  2^{|w_1||w_2|}  + 1 / 2^{|w_1||w_2|}   = 1/2^{|w_2|}.\]
   Similarly,  $-1/2^{|w_2|} \leq -1/2^{|w_1w_2|} + x_{w_1}/2^{|w_2|} < x - x_{w_2}  $. Therefore, $-1/2^{|w_2|} < x -x_{w_2} < 1/2^{|w_2|}.$
   
   Since an analogous argument can be made for the $y$-coordinate, it follows that the arbitrary point  $(x, y)$ from $c(w_1 w_2)$ is  situated in $c(w_2)$.

\end{conditionalproof}

 Lemma~\ref{lem:inclusion} can now be used to show that the $FCGR_k(s)$  matrix defined in Definition~\ref{def:grid_def} through discretizing $CGR(s)$ into grid cells of order $k$ (i.e., at resolution $2^k \times 2^k$), can also be obtained by counting  $occ(s, w)$ (the number of occurrences of the $k$-mer $w$ in the sequence $s$) for each $w \in \Sigma^k$.

\begin{theorem}
\label{thm:main_thm_fcgr}
    Given a DNA sequence $s \in \Sigma^n$, and a $k$-mer $w \in \Sigma^k$, where  $1 \leq k \leq n$,   we have   $$ occ(s, w) = \mbox{card}(CGR(s) \cap c(w)).  $$  
\end{theorem}

\begin{proof}
For each $0\leq i\leq n$, let $s_i$ denote the prefix of length
$i$ of $s$, and let $p_i$ be the corresponding point generated by $s_i$ in  $CGR(s)$. We first prove that
\[
occ(s,w)\leq card\bigl(CGR(s)\cap c(w)\bigr).
\]
Consider an occurrence of $w$ in $s$ ending at some position $i$,
where $k\leq i\leq n$. Then there exist $u,z\in\Sigma^*$, with
$|u|=i-k$, such that $s=uwz$; hence $s_i=uw$. The corresponding CGR
point $p_i=p_{\mathrm{last}}(uw)$ is the centre of $c(uw)$, and
therefore belongs to $c(uw)$. Lemma~\ref{lem:inclusion} gives
$c(uw)\subseteq c(w)$ and thus 
$p_i\in CGR(s)\cap c(w)$.

Different occurrences of $w$ have different ending positions and hence
determine different prefixes $s_i$. Since $p_{\mathrm{last}}$ is
injective, these prefixes determine distinct CGR points. Therefore,
each occurrence of $w$ determines a distinct point of
$CGR(s)\cap c(w)$, proving the first inequality.

We now prove that
\[
card\bigl(CGR(s)\cap c(w)\bigr)\leq occ(s,w).
\]

Let $p\in CGR(s)\cap c(w)$. Since
$p\in CGR(s)$, there exists
$i\in\{0,\ldots,n\}$ such that
$
p=p_i=p_{last}(s_i),$ 
where $s_i$ is the prefix of $s$ of length $i$. We show first that
$i\geq k$.
If $i=0$, then $p_0=(0,0)$ lies on the boundary of some grid cells of order $k$, hence it belongs to no open grid cell of order $k$. If $1\leq i<k$,
equation~\ref{eq:P_last(w)} shows that each coordinate of $p_i$ has the form
$q/2^i$, for some $q\in\mathbb Z$. Since
\[
\frac{q}{2^i}
=
-1+\frac{(q+2^i)2^{k-1-i}}{2^{k-1}},
\]
$p_i$ is on the boundary of grid cells of order $k$. 
Thus, also in this case, $p_i$ lies on a grid line of order $k$ and hence
belongs to no grid cell of order $k$. By Proposition~\ref{prop:correspondence},
$c(w)$ is a grid cell of order $k$, contradicting $p_i\in c(w)$. Hence
$i\geq k$.

Let $v\in\Sigma^k$ be the length-$k$ suffix of $s_i$, so that
$s_i=uv$ for some $u\in\Sigma^*$. The point
$p_i=p_{\mathrm{last}}(uv)$ is the centre of $c(uv)$ and therefore
belongs to $c(uv)$. {Lemma~\ref{lem:inclusion} gives
$c(uv)\subseteq c(v)$, hence 
$p_i \in c(v)$.} 
Since also $p_i\in c(w)$, and cells associated with distinct
$k$-mers are disjoint, it follows that $v=w$. Consequently, the point $p_i$ comes from an occurrence of $w$
 in $s$, ending at position $i$.
Distinct points determine distinct
ending positions, and hence distinct occurrences of $w$ in $s$. Therefore
\[
card\bigl(CGR(s)\cap c(w)\bigr)\leq occ(s,w).
\]
Together with the first inequality, this proves the result.
 \end{proof}

\begin{corollary}
\label{corollary:cgr2fgr}
 Let $s \in \Sigma^n$ be a sequence, and let $1\leq k \leq n$ be a $k$-mer length.  Computing  $FCGR_k(s)$ by discretizing $CGR(s)$  into grid cells of order $k$  as defined in Definition \ref{def:grid_def} (i.e., at resolution $2^k \times 2^k$)  is equivalent to counting the number of occurrences of  $k$-mers  in the sequence $s$.
\end{corollary}
\begin{conditionalproof}
It follows from Theorem~\ref{thm:main_thm_fcgr}, Proposition \ref{prop:correspondence} and the bijection that it establishes.
\end{conditionalproof}

Importantly, we now observe that in  \cite{hao2000} one finds a definition of   ``FCGR of order $k$ of a sequence $s$'' via Kronecker products \iftoggle{arxiv}{(Definition~\ref{def:freq_def} in \cite{hao2000})}{} that is {\it different} from our Definition \ref{def:grid_def}.  The advantage of the concept as defined in Definition \ref{def:grid_def} is that, besides being equivalent to computing the counts  of $k$-mers, $FCGR_k(s)$ in Definition \ref{def:grid_def} is a discretization of  $CGR(s)$, at  resolution $2^k \times 2^k$, and it is thus both visually similar and obtainable from $CGR(s)$. In contrast, the FCGR of order $k$ of a sequence $s$ as defined
in~\cite{hao2000} is not obtained by discretizing $CGR(s)$, and it is
visually different from $CGR(s)$.



We conclude this section with an additional geometric property of CGR
cells. The {\it closed CGR cell associated with a $k$-mer $w$}, denoted by 
$\overline{c(w)}$, is the union of $c(w)$ with its boundaries (sides of the cell).
 The following result describes the hierarchical structure of these cells (see  Figure~\ref{fig:cell_structure}):
$\overline{c(w)}$ is the union of the closed cells associated with all
words of a fixed length having $w$ as a suffix.

\begin{proposition}
\label{prop:cell_hierarchy}
  Let $k \geq 1$ and $n\geq 1$. For a given $k$-mer $w \in \Sigma ^k$ we have that $$\overline{c(w)} = \bigcup_{u \in \Sigma^n}\overline{c(u w)}.$$   
    
\end{proposition}
\begin{conditionalproof}
    We prove the statement, for all $k\geq 1$ and $w\in\Sigma^k$,
by induction on $n$.
    
    \noindent
    {\bf Base Case.} For $n=1$, we have to prove that 
    \[\overline{c(w)} = \bigcup_{a \in \Sigma}\overline{c(a w)}. \]
    Let $p_{last}(w) = (x_{w},y_{w})$ and let $label(a)=(x_a,y_a)$. By definition of $\overline{c(w)}$,
    \[\overline{c(w)} = \{(x,y)|\;\; -1/2^{|w|}\leq x-x_{w} \leq 1/2^{|w|},\; -1/2^{|w|}\leq y-y_{w} \leq 1/2^{|w|}\}.\]
    By Lemma~\ref{lem:decom} and the definition of  $\overline{c(a w)}$, we have
    \[\overline{c(a w)} = \{(x,y)|\;\; \frac{-1 + x_a }{2^{|w|+1}}\leq x-x_{w} \leq \frac{1 + x_a }{2^{|w|+1}},\;\; \frac{-1 + y_a }{2^{|w|+1}}\leq y-y_{w} \leq \frac{1 + y_a }{2^{|w|+1}}\}.\]

   \noindent
    Since $x_a, y_a \in \{ -1, 1 \}$, it suffices to consider all possible pairs in $ \{ -1, 1 \} \times \{ -1, 1 \}$. 
    Substituting each of these pairs into the preceding equation and taking their union, leads to the desired range for points in $\overline{c(w)}$, from which it follows that $\overline{c(w)} = \bigcup_{a \in \Sigma} \overline{c(a w)}.$


    \noindent
    {\bf Inductive Step.}  Assume  that the statement holds for  some $i\geq1$,  and  show that it holds for $i+1$.
    Note that
    \[ \bigcup_{w' \in \Sigma^{i+1}}\overline{c(w' w)} = \bigcup_{a \in \Sigma} \bigcup_{w'' \in \Sigma^i}\overline{c(w'' a w)}.\]
    Since  by the induction hypothesis, we have $\bigcup_{w'' \in \Sigma^i}\overline{c(w'' a w)} = \overline{c(a w)}$.  Using the base case again yields $\overline{c(w)} = \bigcup_{a \in \Sigma}\overline{c(a w)}$, which completes the inductive step.
\end{conditionalproof}

Proposition~~\ref{prop:cell_hierarchy} makes the hierarchical subdivision of CGR cells explicit. For example, as illustrated in Figure~\ref{fig:cell_structure}, the cell $c(C)$ is subdivided into
the four cells $c(AC)$, $c(CC)$, $c(GC)$, and $c(TC)$, according to the
nucleotide preceding $C$; the corresponding closed cells completely cover
$\overline{c(C)}$. More generally, increasing the length of the preceding
context by one nucleotide refines each cell into four subcells, yielding
progressively finer resolutions.

\section{From $k$-mer Count Vectors to Synthetic DNA}\label{sec:k_mer_freq}

This section first defines the $k$-mer frequency vector of a DNA sequence
and the corresponding empirical $k$-mer distribution, and establishes an
explicit correspondence between the components of this vector and the
entries of the corresponding $FCGR_k$ (Lemma~\ref{lem:fcgr_idx2kmer} and Proposition~\ref{prop:fgr_idf2lexi}). We then consider general $k$-mer count vectors and introduce the notion of marginal balance constraints, motivated by the
consistency relations that overlaps between consecutive $k$-mers impose on the $k$-mer count vector induced by a DNA sequence. For any input $k$-mer count vector satisfying these constraints and
having sufficiently large total count, we  show how to construct a synthetic
DNA sequence whose empirical $k$-mer distribution approximates the normalized
input vector, with an explicit error bound
(Theorem~\ref{main-theorem-algorithm}).


\begin{definition}
\label{def:idx}
Given $k\geq 1$ and a $k$-mer \( w=a_1\dots a_k \in \Sigma^k \), we define the index function $\text{idx}:\Sigma^k \rightarrow \{0, \textcolor{magenta}{\ldots}, 4^k-1\}$ as:
\begin{equation}\label{eq:kmer2idx}
\text{idx}(w) = \sum_{t=1}^{|w|} 4^{|w|-t}\times \xi(a_t),
\end{equation}
where the labelling function $\xi: \Sigma \rightarrow \{0,1,2,3\}$ assigns each nucleotide to an integer as follows:
$$
\xi(A) = 0,\; \xi(C) = 1,\; \xi(G) = 2,\; \xi(T) = 3.
$$
\end{definition}





 Definition~\ref{def:idx} interprets each $k$-mer $w$ as a base 4 numeral via the digit assignment $\xi(\cdot)$. 
 Note that the function $\text{idx}$ is a bijection that induces a natural ordering on $\Sigma^k$, where for $u, v \in \Sigma^k$, we write $u < v$ if and only if $\mathrm{idx}(u) < \mathrm{idx}(v)$. Based on the label assignment  $\xi(\cdot)$, this ordering corresponds to the lexicographic order given by the nucleotide ordering $A < C < G < T$.

\begin{definition}[$k$-mer frequency vector] Given $k \geq 1$ and a DNA sequence $s$, the $k$-mer frequency vector $F_k(s)$ is a vector in $\mathbb{N}^{4^k}$ defined as 
$F_k(s)= (occ(s, w_0), \ occ(s,w_1), \dots, \ occ(s, w_{4^k-1}))$ 
where $w_i = \text{idx}^{-1}(i)$ is the  \(k\)-mer corresponding to index $i$ under the mapping $\text{idx}$ defined in \eqref{eq:kmer2idx}.
\end{definition}

More generally, we call any vector
$c=(c_w)_{w\in\Sigma^k}\in\mathbb N^{4^k}$, with coordinates ordered
according to $\operatorname{idx}$  in \eqref{eq:kmer2idx}, a {\it $k$-mer count vector.}
Thus, $F_k(s)$ is the $k$-mer count vector induced by the sequence $s$.

The following lemma identifies the $k$-mer associated with each position
of the $FCGR_k(s)$ matrix, and Proposition \ref{prop:fgr_idf2lexi} determines the position of this $k$-mer in the $k$-mer frequency vector $F_k(s)$.
\begin{lemma}
\label{lem:fcgr_idx2kmer}
Let $k\geq 1$ and let $0\leq i,j\leq 2^k-1$, with binary expansions
$
i=\sum_{\ell=0}^{k-1}\alpha_\ell 2^\ell,$ $
j=\sum_{\ell=0}^{k-1}\beta_\ell 2^\ell,
$
where $\alpha_\ell,\beta_\ell\in\{0,1\}$. Then there exists a unique
$k$-mer $w=a_1\cdots a_k\in\Sigma^k$ such that
\[
cell_k(i,j)=c(w),
\]
where
\begin{equation}
\label{eq:fcgr_idx_2_matrix}
a_\ell=
label^{-1}
\bigl(2\beta_{\ell-1}-1,\,
1-2\alpha_{\ell-1}\bigr),
\qquad 1\leq \ell\leq k.
\end{equation}
\end{lemma}
\begin{conditionalproof}
{ Equation~\ref{eq:index} in Proposition~\ref{prop:correspondence} provides a mapping from each $k$-mer $w \in \Sigma^k$ to one of the well-defined grid cells $cell_k(i_w,j_w)$ in the FCGR:
$$
     i_w=\frac{2^k-1-\sum_{l=1}^k y_l\,2^{l-1}}2,\quad
     j_w=\frac{2^k-1+\sum_{l=1}^k x_l\,2^{l-1}}2
$$

Since distinct $k$-mers have distinct last CGR points, hence distinct cell centres, the function
$
\Sigma^k\longrightarrow\{0,\ldots,2^k-1\}^2,$ that maps  $
w\mapsto(i_w,j_w),$
is injective. Moreover, since $|\Sigma^k|=2^k\times2^k=4^k$, this injection is a bijection onto all grid-indices $(i,j)$.  In particular, for any given $(i,j)$ there is a unique $k$-mer $w$ with $cell_k(i,j)=c(w)$. 

Now fix the indices $i,j$ from the statement of the lemma, and let
$w=a_1\cdots a_k$ be the unique $k$-mer such that
$\operatorname{cell}_k(i,j)=c(w)$.  
Applying Proposition~\ref{prop:correspondence}} to this $w$, the indices $i,j$ satisfy
$$j = \frac{1}{2} \left(\sum_{l=1}^k 2^{l-1} \cdot (1 + x_l)\right), \quad i = \frac{1}{2} \left(\sum_{l=1}^k 2^{l-1} \cdot (1 - y_l)\right).$$

Considering the binary expansion of the indices, we get the following equations:
$$j = \sum_{l=0}^{k-1}\beta_l \cdot 2^{l}  = \sum_{l=1}^k 2^{l-1} \cdot \frac{(1 + x_l)}{2}, \quad i = \sum_{l=0}^{k-1}\alpha_l \cdot 2^l = \sum_{l=1}^k 2^{l-1} \cdot \frac{(1 - y_l)}{2}. $$
Solving for $x_l$ and $y_l$, we obtain the correspondence with the coefficients in the binary expansion:
\begin{equation}
  y_l = 1 - 2\alpha_{l-1} , \quad x_l=2\beta_{l-1}-1  
\end{equation}
Finally, by Definition~\ref{def:cgr_sqr} we get that $a_l = label^{-1}(x_l,y_l) = label^{-1}( 2\beta_{l-1}-1, 1 - 2\alpha_{l-1})$.
\end{conditionalproof}
Note that   Proposition~\ref{prop:correspondence}  and Lemma~\ref{lem:fcgr_idx2kmer}  describe the same correspondence, but in opposite
directions: Proposition~\ref{prop:correspondence}   determines the grid-cell indices associated with a
given $k$-mer, while Lemma~4.1 recovers the unique $k$-mer associated with a
given pair of grid-cell indices. Proposition~\ref{prop:fgr_idf2lexi} will use the latter
correspondence, together with the indexing function $\operatorname{idx}$, to
identify which component of the $k$-mer frequency vector $F_k(s)$ is represented
by the FCGR entry at position $(i,j)$.


\begin{proposition}
\label{prop:fgr_idf2lexi}
Let $k\geq 1$, $n\geq k$, $s\in\Sigma^n$, and let
$0\leq i,j\leq 2^k-1$, with their binary expansions
$i=\sum_{\ell=0}^{k-1}\alpha_\ell 2^\ell,$
$j=\sum_{\ell=0}^{k-1}\beta_\ell 2^\ell,$
where $\alpha_\ell,\beta_\ell\in\{0,1\}$.
Then the entry $\operatorname{FCGR}_k(s)(i,j)$ corresponds to the
$\tau$-th component of the $k$-mer frequency vector $F_k(s)$, where
\begin{equation}
\tau=
\sum_{\ell=0}^{k-1}
4^{k-\ell-1}\cdot \,
\xi\!\left(label^{-1}
\bigl(2\beta_\ell-1,\,
1-2\alpha_\ell\bigr)
\right).
\end{equation}
Equivalently, $FCGR_k(s)(i,j)
=
F_k(s)_\tau
=
occ(s,w_\tau).$
\end{proposition}

\begin{proof}
 The idea is that the position $(i,j)$ first determines a unique
$k$-mer, and the index function then determines the position of this $k$-mer
in the frequency vector.

Indeed, by Lemma~\ref{lem:fcgr_idx2kmer}, the position $(i,j)$ determines a unique $k$-mer
$w=a_1\cdots a_k$ such that $cell_k(i,j)=c(w),$ 
where
$
a_\ell
= label^{-1}
\bigl(2\beta_{\ell-1}-1,\,1-2\alpha_{\ell-1}\bigr), 1\leq \ell\leq k.
$
Therefore, by Definition~\ref{def:idx},
\[
\operatorname{idx}(w)
=
\sum_{\ell=1}^{k}4^{k-\ell}\xi(a_\ell)
=
\sum_{\ell=0}^{k-1}
4^{k-\ell-1}
\xi\!\left(
label^{-1}
\bigl(2\beta_\ell-1,\,1-2\alpha_\ell\bigr)
\right)
=
\tau.
\]
Hence $w=w_\tau$, and thus
$cell_k(i,j)=c(w_\tau)$. It follows from Definition~\ref{def:grid_def} and
Theorem~\ref{thm:main_thm_fcgr} that
\[
FCGR_k(s)(i,j)
=
\operatorname{card}\bigl(
CGR(s)\cap c(w_\tau)
\bigr)
=
\operatorname{occ}(s,w_\tau).
\]
\end{proof}

Proposition~\ref{prop:fgr_idf2lexi} establishes the correspondence between the entries of the
$FCGR_k(s)$ matrix and the components of the $k$-mer frequency vector
$F_k(s)$. Since the entries of  $F_k(s)$ depend on the sequence length, we normalize
it by the total number of $k$-mers, to obtain the corresponding empirical $k$-mer distribution.

\begin{definition}[empirical $k$-mer distribution of a sequence]
Let $k\geq 1$ and let $s\in\Sigma^n$ be a sequence of length $n$ with $n\geq k$. Then $\theta_s$, the empirical $k$-mer distribution
of  $s$, is defined as
\[
\theta_s=\frac{1}{n-k+1} \cdot F_k(s).
\]
\end{definition}

{Since the components of $\theta_s$ are nonnegative and sum to $1$, we have
$\theta_s\in\Delta^{4^k-1}$, where
$
\Delta^{4^k-1}
=
\left\{
x\in\mathbb{R}_{\geq 0}^{4^k}
\;\middle|\;
\sum_{i=0}^{4^k-1}x_i=1
\right\}
$
is the $(4^k-1)$-dimensional probability simplex.}


Note that the overlap between consecutive $k$-mers  in a sequence imposes consistency conditions
on their counts. Indeed, apart from the initial and terminal $(k-1)$-mers of a
finite DNA sequence, every occurrence of a $(k-1)$-mer as a prefix of
a $k$-mer is paired with its occurrence as a suffix of the preceding
$k$-mer. Motivated by this near-balance property, we say that a $k$-mer count vector
$c=(c_w)_{w\in\Sigma^k}$ satisfies the {\it (exact) marginal balance
constraints} if
\begin{equation}
\sum_{a\in\Sigma}c_{va}
=
\sum_{a\in\Sigma}c_{av}
\qquad\mbox{for every }v\in\Sigma^{k-1}.
\label{eq:marginal_constraint}
\end{equation}


Given a target $k$-mer count vector $\mathbf{c}$ satisfying the
marginal balance constraints, our objective is to construct a synthetic DNA
sequence whose empirical $k$-mer distribution approximates the
normalized vector induced by $\mathbf{c}$. A closely related problem has
been studied in genome assembly, where sequence reconstruction from
$k$-mer compositions is formulated using Eulerian traversals of de
Bruijn graphs~\cite{Pevzner_Eulerian_2001,SPADES_Pevzner,MILLER2010315}.
Our construction uses a de Bruijn multigraph and provides an explicit
bound on the approximation error.

\begin{definition}
A directed multigraph $M$ is a pair $(V, E)$, where $V$ is a set of vertices, and $E$ is a multiset of ordered pairs from $V \times V$, called edges. Loops and parallel edges are permitted. 
\end{definition}

\begin{figure}[!hpt]
    \centering
    \begin{minipage}[b]{0.45\linewidth}
        \centering
        \includegraphics[width=0.8\linewidth]{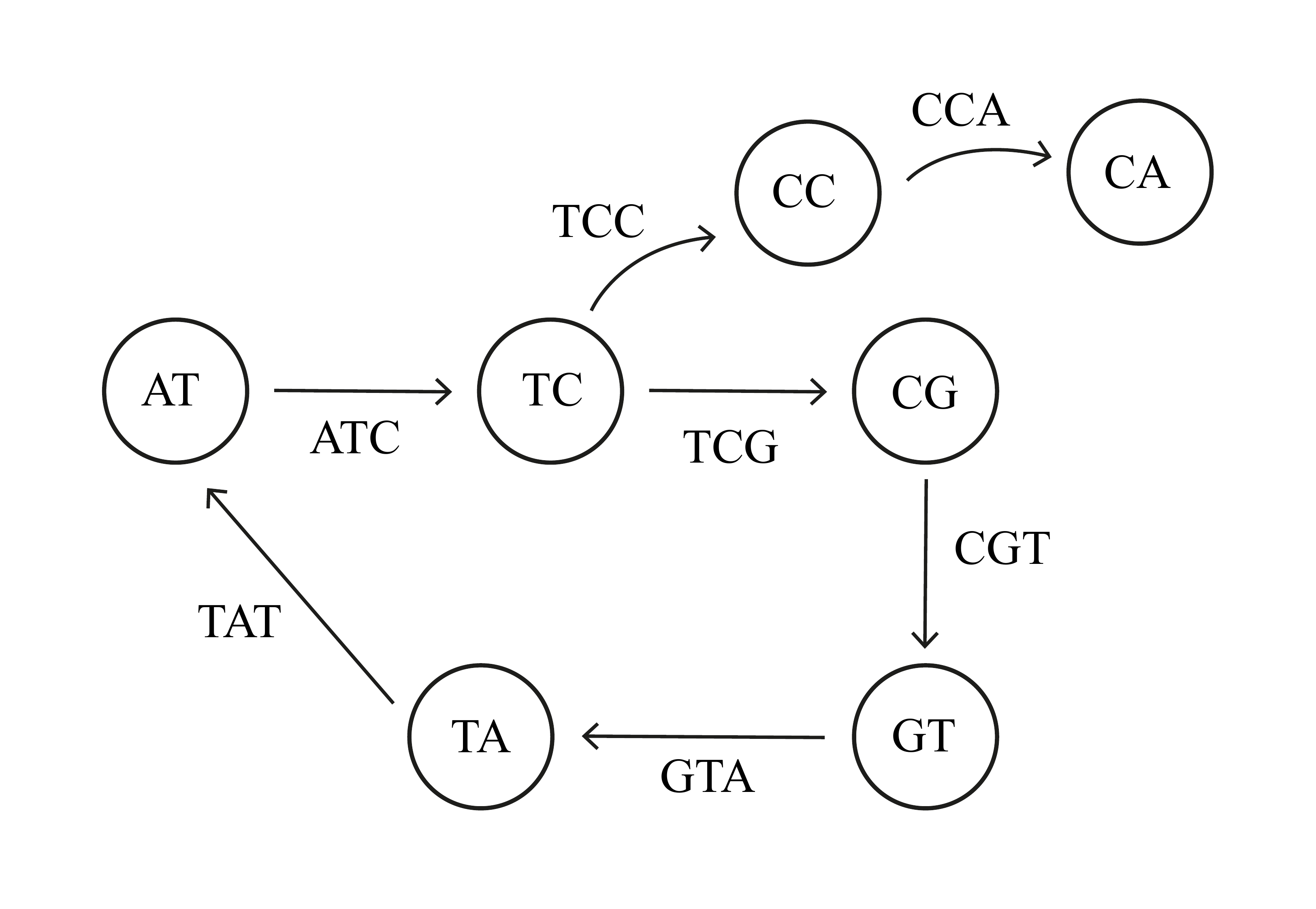}
        \caption*{(a) $\textsc{De Bruijn}_3(\texttt{ATCGTATCCA})$}
    \end{minipage}
    \hfill
    \begin{minipage}[b]{0.45\linewidth}
        \centering
        \includegraphics[width=0.8\linewidth]{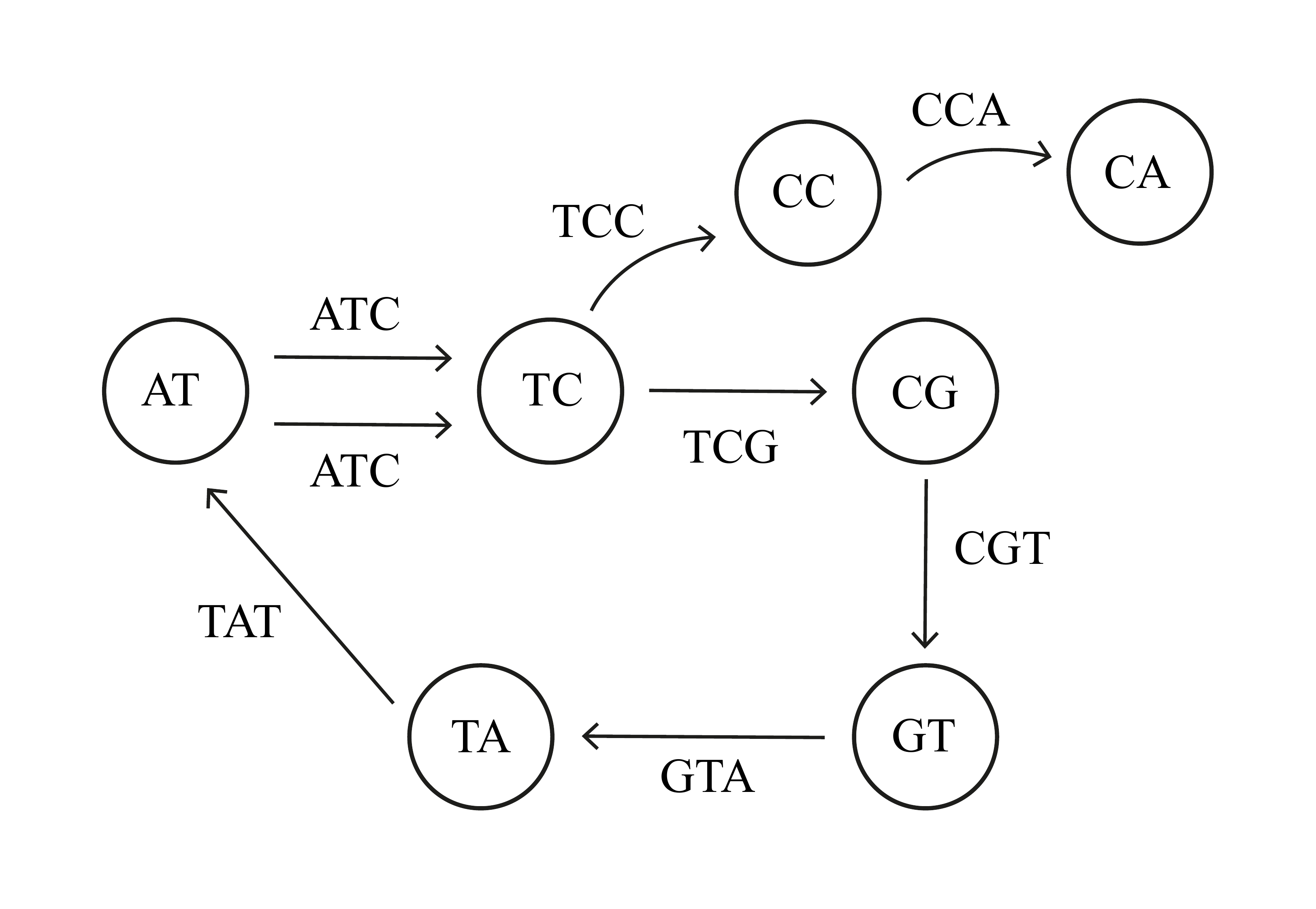}
        \caption*{(b) $\textsc{De Bruijn}^{+}_3(\texttt{ATCGTATCCA})$}
    \end{minipage}
    \caption{The $3$-mer De Bruijn graph (De Bruijn multigraph without edge multiplicity)
 and $3$-mer De Bruijn multigraph induced by 
$s=\mathtt{ATCGTATCCA}$. The vertices are the distinct
$2$-mers occurring as prefixes or suffixes of the $3$-mers in $s$.
In (a), each distinct $3$-mer occurring in $s$ is represented by one
directed edge from its $2$-mer prefix to its $2$-mer suffix. In (b),
each edge appears with multiplicity equal to the number of occurrences
of the corresponding $3$-mer in $s$. Here,
$\mathtt{ATC}$ occurs twice and therefore gives two parallel edges,
whereas every other $3$-mer occurs once.}
    \label{fig:debruijn_example}
\end{figure}

\begin{definition}
\label{def:db_multigraph}
Let $k \geq 2$, $n \geq  k$, and $s \in \Sigma^n$. The {\it $k$-mer  De Bruijn multigraph induced by $s$}, denoted $\operatorname{DeBruijn}_k^{+}(s)$, is  the directed multigraph $\bigl(V_{k-1}(s),\,E_k(s)\bigr)$, 
where the set of vertices is
$
V_{k-1}(s)
\;=\;
\bigl\{\,v\in\Sigma^{k-1}\big|\;v\text{ is a substring of }s \bigr\},
$
and $E_k(s)$ is the multiset of directed edges in which, for every
$w\in\Sigma^k$, the edge $\operatorname{Pref}_{k-1}(w)\longrightarrow \operatorname{Suff}_{k-1}(w)$ has multiplicity $\operatorname{occ}(s,w)$.

\end{definition}
More generally, for a $k$-mer count vector
$c=(c_w)_{w\in\Sigma^k}$, let $G(c)$ be the directed multigraph
with vertex set $\Sigma^{k-1}$ and $c_w$  copies of the
edge $
\operatorname{Pref}_{k-1}(w)\longrightarrow\operatorname{Suff}_{k-1}(w)$
for every $w\in\Sigma^k$. We call $G(c)$ the {\it $k$-mer   De Bruijn
multigraph induced by $c$}.   Note that $\operatorname{DeBruijn}_k^{+}(s)$ contains only the $(k-1)$-mers occurring
in $s$, whereas $G(F_k(s))$ has vertex set $\Sigma^{k-1}$; the two
multigraphs coincide after the isolated vertices of $G(F_k(s))$ are discarded.
Figure~\ref{fig:debruijn_example}(b) illustrates the $k$-mer De Bruijn  multigraph $G(F_k(s))$ induced by the
$k$-mer count vector of a sequence $s$. 
If such a multigraph admits an Eulerian circuit, traversing its edges in circuit order and writing the $k$-mer corresponding to the first edge, followed by the last symbol of each subsequent edge, produces a DNA sequence realizing the prescribed counts. Note that an Eulerian circuit is generally \emph{not} unique. Euler's theorem characterizes when such a circuit exists.


Given a directed multigraph $G = (V, E)$, recall that the in-degree $\operatorname{in}(v)$ (respectively out-degree $\operatorname{out}(v$))  of a vertex $ v \in V$  is defined as the number of its incoming (respectively outgoing)  edges, counted with multiplicities, that a vertex $v$ is called balanced if $\operatorname{in}(v) = \operatorname{out}(v)$, and that $G$ is called balanced if it is balanced at every vertex.  A vertex $v$ is isolated if $\operatorname{in}(v) = \operatorname{out}(v) = 0$. The graph $G$ is strongly connected if, for every $u,v\in V$, there is a
directed path from $u$ to $v$, and weakly connected if its underlying
undirected graph is connected.


\begin{theorem}[{\cite[Section 10.5, Exercise 16]{Rosen}}] 
\label{thm:Euler-Rosen}
A directed multigraph with no isolated vertices has an Eulerian circuit if and only if the graph is weakly connected and the in-degree and out-degree of each vertex are equal.
\end{theorem}

For the $k$-mer De Bruijn multigraph $G(c)$ induced by a $k$-mer count vector $c$,
the out-degree and in-degree of a vertex $v\in\Sigma^{k-1}$ are respectively
$$
\operatorname{out}(v)=\sum_{a\in\Sigma} c_{va}, \qquad
\operatorname{in}(v)=\sum_{a\in\Sigma} c_{av}.$$
Consequently, the marginal balance constraints (equation~\ref{eq:marginal_constraint}) are precisely the condition
that every vertex of $G(c)$ has equal in-degree and out-degree.

By Theorem~\ref{thm:Euler-Rosen}, after isolated vertices are discarded,
the only additional condition required for $G(c)$ to admit an Eulerian
circuit is weak connectivity. Theorem~\ref{main-theorem-algorithm} shows
how to overcome this possible connectivity obstruction by adding a
controlled number of edges. More precisely, it proves that, for every prescribed error
tolerance $0<\varepsilon<1$, an input $k$-mer count vector satisfying the
marginal balance constraints and having sufficiently large total count can
be used to construct a synthetic DNA sequence $s$ such that
$
\|\theta_s-\theta\|_1<\varepsilon,$
where $\theta$ is obtained by normalizing the input count vector. Here, for
$x=(x_w)_{w\in\Sigma^k}\in\mathbb{R}^{4^k}$, the $\ell_1$-norm is defined by
$
\|x\|_1=\sum_{w\in\Sigma^k}|x_w|.$

\begin{theorem}
\label{main-theorem-algorithm}
Let $k\ge 2$, let $0<\varepsilon<1$, and let $n>k$ satisfy
\[
n>
\frac{(2-\varepsilon)(k-1)4^{k-1}}{\varepsilon}
+k-1.
\]
For every $k$-mer count vector
$
\mathbf{c}=(c_w)_{w\in\Sigma^k}\in\mathbb{N}^{4^k}
$
such that
\[
N = \sum_{w\in\Sigma^k}c_w=n-k+1
\qquad\text{and}\qquad
\sum_{a\in\Sigma}c_{va}
=
\sum_{a\in\Sigma}c_{av}
\quad
\text{for every }v\in\Sigma^{k-1},
\]
one can effectively construct a DNA sequence $s$ whose empirical $k$-mer
distribution $\theta_s$ satisfies
\[
\|\theta_s-\theta\|_1<\varepsilon,
\qquad
\text{where }
\theta=\frac{\mathbf{c}}{n-k+1}.
\]
\end{theorem}


\begin{proof} 
For the $k$-mer count vector $c$ in the theorem statement, let
$G=G(c)$ be the $k$-mer De Bruijn multigraph induced by $c$, and let
$C_1,\ldots,C_t$ be an arbitrary enumeration of the strongly
connected components of the subgraph of $G$ induced by its
non-isolated vertices. For each $i\in\{1,\ldots,t\}$, choose an
arbitrary vertex $v_i\in C_i$. We now connect these components cyclically, in the order $
C_1,C_2,\ldots,C_t,C_1,$ as follows.
For each consecutive pair
$
(v_1,v_2),\ldots,(v_{t-1},v_t),(v_t,v_1),$
construct a directed path between the two vertices as follows.
If the initial vertex is $b_1\cdots b_{k-1}$ and the terminal
vertex is $a_1\cdots a_{k-1}$, successively append the letters
$a_1,\ldots,a_{k-1}$. This gives a directed sequence $$
b_1\cdots b_{k-1}
\to
b_2\cdots b_{k-1}a_1
\to\cdots\to
a_1\cdots a_{k-1}, $$
in which every edge is of the form
$
\operatorname{Pref}_{k-1}(w)\longrightarrow\operatorname{Suff}_{k-1}(w), w\in\Sigma^k.$
Removing  cycles, if necessary, yields a directed path of length
at most $k-1$, between the vertices of any pair $(v_j, v_{j+1})$. Denote the resulting paths by $P_1,\ldots,P_t$,
where $P_i$ connects $v_i$ to $v_{i+1}$ for $1\leq i<t$, and
$P_t$ connects $v_t$ to $v_1$. If $t=1$, let $P_1$ be the trivial
path at $v_1$.

We now add to $G$ all edges occurring in the paths
$P_1,\ldots,P_t$. For each $w\in\Sigma^k$, let $d_w$ be the number
of added copies of the edge
$
\operatorname{Pref}_{k-1}(w)\longrightarrow\operatorname{Suff}_{k-1}(w),$
and let $d=(d_w)_{w\in\Sigma^k}.$ Define the augmented count vector
$c^*=(c_w^*)_{w\in\Sigma^k}$ by
$c_w^*=c_w+d_w$ for every $w\in\Sigma^k.$

The total number $B$ of added edges satisfies
\[
B\textcolor{blue}{:}=\sum_{w\in\Sigma^k} d_w
\leq t(k-1)
\leq (k-1)4^{k-1}.
\]

Hence
\[
\sum_{w\in\Sigma^k} c_w^*
=
\sum_{w\in\Sigma^k}(c_w+d_w)
=
N+B.
\]

Let $G^*$ be the multigraph obtained from $G(c^*)$ by discarding all isolated
vertices.  The resulting multigraph $G^*$ has equal in-degree and out-degree at every
vertex and is strongly connected.
Indeed, the paths $P_1,\ldots,P_t$ are joined cyclically, so the added edges
contribute equally to the in-degree and out-degree of every vertex.
Thus, the added edges preserve balance, and since $G$ is balanced, so is
$G^*$.


Moreover, the paths $P_1,\ldots,P_t$ connect the strongly connected
components $C_1,\ldots,C_t$ cyclically. Every internal vertex of an
added path can be reached from its initial component and can reach its
terminal component.
Hence every non-isolated vertex of $G^*$ can reach every other, so $G^*$ is
strongly connected, and therefore weakly connected. Since every vertex has
equal in-degree and out-degree, Theorem~\ref{thm:Euler-Rosen} implies that
$G^*$ admits an Eulerian circuit. Since $\sum_{w\in\Sigma^k}c_w^*=N+B$, the Eulerian circuit contains
$N+B$ edges.

Starting with the $(k-1)$-mer corresponding to any
initial vertex of the Eulerian circuit and successively appending the
last letter of each traversed edge now yields a DNA sequence $s$ of length
\[
|s|=(N+B)+(k-1)=n+B,
\]
whose $k$-mer count vector is $F_k(s)=c^*=c+d$. Let
$\theta=c / N,\theta_s= (c+ d)/(N+B).$ Then

\begin{align}
\|\theta_s-\theta\|_1
&=
\sum_{w\in\Sigma^k}
\left|
\frac{c_w+d_w}{N+B}-\frac{c_w}{N}
\right|
=
\sum_{w\in\Sigma^k}
\left|
\frac{N(c_w+d_w)-(N+B)c_w}{N(N+B)}
\right| \nonumber \\[0.5ex]
&=
\sum_{w\in\Sigma^k}
\left|
\frac{Nd_w-Bc_w}{N(N+B)}
\right|
\le
\frac{1}{N(N+B)}
\sum_{w\in\Sigma^k}
\left(Nd_w+Bc_w\right)
= \frac{NB + BN}{N(N+B)} =
\frac{2B}{N+B}. \label{eq:simplification}
\end{align}

Set $A=(k-1)4^{k-1}$. Since $B\le A$ and the function
$2x/(N+x)$ is increasing for $x\ge0$,  we have
\[
\|\theta_s-\theta\|_1
\le
\frac{2A}{N+A}.
\]

{Since $N=n-k+1$ and $A=(k-1)4^{k-1}$, the  lower-bound  hypothesis of the theorem is
equivalent to
$
N>\frac{(2-\varepsilon)A}{\varepsilon},$
or, equivalently,
$
\frac{2A}{N+A}<\varepsilon.$
The preceding estimate therefore yields
$\|\theta_s-\theta\|_1<\varepsilon$.}

\end{proof}
Operationally, Theorem~\ref{main-theorem-algorithm} takes as input
$k$, an error tolerance $\varepsilon$, and a target $k$-mer count vector
$c$ satisfying the marginal balance constraints. Its total count
$N=\sum_{w\in\Sigma^k}c_w$ determines $n=N+k-1$; if this value of $n$
satisfies the lower bound in the theorem, the construction returns a
DNA sequence whose empirical $k$-mer distribution is within
$\varepsilon$ of the normalized target $c/N$. For illustration, when $k=3$ and $\varepsilon=0.01$, Theorem~\ref{main-theorem-algorithm}
requires $n\geq 6{,}371$, equivalently $N\geq 6{,}369$. At this
threshold, the construction produces a synthetic DNA sequence of length at most
$6{,}403$ bp that approximates the input $k$-mer distribution within the required error margin.

Finally, if $c=F_k(s)$ is the $k$-mer count vector of a finite linear DNA
sequence $s$ of length at least $k$, a count vector satisfying the marginal balance constraints
required in Theorem~\ref{main-theorem-algorithm} can be obtained by viewing
$s$ as a linearization of a circular sequence. Adding the $k-1$ wrap-around
$k$-mers created by joining the end of $s$ to its beginning yields such a
count vector, while changing the normalized $k$-mer distribution by an
$\ell_1$-distance that tends to zero as the sequence length increases.

\section{Conclusions and Future Work}

This paper establishes a unified mathematical framework linking Chaos Game Representations (CGRs), Frequency Chaos Game Representations  of order $k$ ($FCGR_k$), and $k$-mer frequency vectors of DNA sequences. We characterize the correspondence between CGR symmetry transformations
and nucleotide permutations and, for a DNA sequence $s$, we prove the
equivalence between the discretization of $CGR(s)$ at resolution
$2^k\times2^k$, the matrix $FCGR_k(s)$, and the $k$-mer frequency vector
of $s$. In this sense, the proposed framework provides a direct route from
sequences to their geometric and frequency representations. We also provide
a partial reverse construction: from a target $k$-mer count vector satisfying
marginal balance constraints, we generate a synthetic DNA sequence whose
empirical $k$-mer distribution approximates the corresponding normalized
target vector. The construction provides explicit upper bounds on the
approximation error, together with sufficient sequence-length conditions
for achieving any prescribed accuracy.
Future work includes tightening the approximation bounds, relaxing the marginal balance constraints, 
and studying uniqueness and other structural properties of the constructed synthetic DNA sequences.

\section*{Acknowledgements} This research  was supported by  Natural Sciences and Engineering Research Council of Canada (NSERC) Discovery Grant, [RGPIN-2023-03663] to L.K.  Thanks to Niousha Sadjadi for Figure~\ref{fig:cell_structure}.\\

\bibliographystyle{abbrvnat}
\bibliography{references}

\end{document}